%% file: draft.tex
\documentclass[11pt,a4paper]{article}
\usepackage{jheppub_1}
\input{preamble}
\title{First-Order Phase Transitions in Large-$N_{c}$ Yang–Mills from Holography}
\author[a,b]{Enrico Morgante}
\author[c,d,e]{Nicklas Ramberg}
\author[f]{Pedro Schwaller}
\affiliation[a]{Dipartimento di Fisica, Università di Trieste,\\ Strada Costiera 11, I-34151 Trieste, Italy}
\affiliation[b]{INFN, Sezione di Trieste,\\ Via Valerio 2, 34127 Trieste, Italy}
\affiliation[c]{SISSA International School for Advanced Studies, Via Bonomea 265, 34136 Trieste, Italy}
\affiliation[d]{INFN Sezione di Trieste, Via Bonomea 265, 34136 Trieste, Italy}
\affiliation[e]{IFPU, Institute for Fundamental Physics of the Universe, Via Beirut 2, 34014 Trieste, Italy
}
\affiliation[f]{\,PRISMA+ Cluster of Excellence \& Mainz Institute for Theoretical Physics,\\ Johannes Gutenberg-Universit{\"a}t Mainz, 55099 Mainz, Germany}

\emailAdd{enrico.morgante@units.it}
\emailAdd{nramberg@sissa.it}
\emailAdd{pedro.schwaller@uni-mainz.de}
\abstract{We discuss the first-order confinement phase transition in the early universe in a dark $\SU{N_c}$ theory, where calculating the critical bubbles demands non-perturbative methods. Employing improved holographic QCD, with its free parameters calibrated against up-to-date lattice data, we derive an effective action and propose a new ansatz for the full kinetic term. We compute the nucleation of critical bubbles and phase-transition parameters, which are subsequently used to predict the associated gravitational-wave spectrum. We discuss the role of the minimal temperature and the small amount of supercooling of the theory.  As an independent consistency check, we compute the surface tension and find good agreement with lattice results when the full kinetic term is retained. Finally, we discuss the failure of the thin-wall approximation for the calculation of the bounce action in the absence of the complete kinetic term.}

\begin{document}
\begin{flushright}
  MITP-26-077\\
  SISSA 18/2026/FISI 
\end{flushright}
\maketitle
\newpage
\section{Introduction}
Symmetry breaking is a ubiquitous phenomenon in physics, frequently arising in the context of phase transitions, which are often first-order. First-order phase transitions (FOPTs) play a pivotal role in various processes, such as the condensation of superfluid $^3\mathrm{He}$~\cite{Tian:2022dzv, Heikkinen:2024any}, the formation of water vapor bubbles, and potentially in scenarios Beyond the Standard Model (BSM) of particle physics. In  scenarios of BSM, FOPTs may naturally occur in the early universe, as the underlying symmetries are restored at high temperatures. 
Within the Standard Model (SM) of particle physics, the known phase transitions (PTs), i.e. the Electroweak and QCD PT — are known to be crossovers~\cite{Kajantie:1996mn, Aoki:2006we}. Hence, a FOPT in the early universe would be a direct signal of BSM physics, provided its associated phenomenological consequences are observable.

Among the most notable phenomenological consequences of a FOPT are the emission of gravitational waves (GWs)~\cite{Hogan:1983ixn, Witten:1984rs, Kosowsky:1991ua, Kamionkowski:1993fg, Schwaller:2015tja, Caprini:2024ofd}, conditions for baryogenesis~\cite{Sakharov:1967dj, Kuzmin:1985mm, Fukugita:1986hr,  Cohen:1990it, Cohen:1993nk, Rubakov:1996vz, Barni:2025ifb, vandeVis:2025efm}, formation of topological defects~\cite{tHooft:1974kcl, Polyakov:1974ek,  Prasad:1975kr, Kibble:1976sj, Vilenkin:1981kz, Vilenkin:1984ib, Missoni:2026mvx}, modified stellar evolution~\cite{Alford:2007xm, Zha:2020gjw, Balkin:2021wea, Balkin:2021zfd}, dark matter structures~\cite{Azatov:2025djv} and perhaps even the production of primordial black holes~\cite{Jedamzik:1999am, Carr:2020gox, Gouttenoire:2023naa, Gouttenoire:2023pxh, Lewicki:2023ioy, Lewicki:2024ghw, Lewicki:2024sfw,  Kierkla:2025vwp, Franciolini:2025ztf, Dokuchaev:2026kcp}.
In particular, GWs from a FOPT remain a motivated search strategy for BSM physics since GWs propagate through the universe mostly undisturbed, probing the universe at the time of emission.

To study a FOPT, the first important goal is to calculate the nucleation rate of critical bubbles, and their subsequent evolution towards PT completion at percolation, in which the GW emission takes place. The critical bubble hinges on a microscopic description of the underlying theory undergoing vacuum decay, often described by an effective action. However, if the microscopic theory is strongly coupled, it may not be possible to compute the effective action from first principles.
One of the most powerful tools to probe the microscopic properties of strongly coupled theories undergoing a FOPT is holography, both in the form of string-theoretic, top-down constructions~\cite{Witten:1998zw, Klebanov:2000hb, Sakai:2004cn, Rebhan:2014rxa, Bigazzi:2020avc, Bigazzi:2020phm} and of phenomenological bottom-up models~\cite{Erlich:2005qh, Karch:2006pv, Gursoy:2007cb, Gursoy:2007er, Gursoy:2008za, Gursoy:2009jd, Ares:2020lbt, Ares:2021nap, Ares:2021ntv, Morgante:2022zvc, Hoyos:2026eoq, Agrawal:2026kck}.

The phenomenological implications of these models are very rich, not only for phase transitions but also for string theory~\cite{Gross:1984dd, Dixon:1985jw, Dixon:1986jc, Acharya:1998pm, Halverson:2015vta}, the EW hierarchy problem~\cite{Craig:2015pha, Barbieri:2015lqa, Low:2015nqa}, and in dark matter model building \cite{Bai:2013xga, Schwaller:2015gea, Asadi:2021pwo, Asadi:2021yml, Carenza:2022pjd, Garcia-Cely:2024ivo, DallaValleGarcia:2026aws, DallaValleGarcia:2026mis}.

In this work, we are interested in the study of the confinement PT for a dark Yang-Mills theory, which we consider as a representative benchmark of a strongly coupled model undergoing a FOPT.
For doing that, we employ the Improved Holographic QCD (IHQCD) model~\cite{Gursoy:2007cb, Gursoy:2007er, Gursoy:2008za, Gursoy:2009jd, Gursoy:2010fj, Gursoy:2016ebw}, which has the virtue that its free parameters can be fitted to reproduce to a good precision lattice data.
In doing that, we generalize and extend previous studies of IHQCD and its cosmology~\cite{Morgante:2022zvc} for generic $N_c\gtrsim3$.

The outline of this work is as follows. In Sec.~\ref{sec:YMCosmo} we describe the dark Yang-Mills sector and the assumptions on the cosmological setup.
In Sec.~\ref{sec:IHQCDRev} we review the IHQCD model and compute its equilibrium thermodynamics.
In Sec.~\ref{sec:QGPLat} we perform a new fit of the free parameters to up-to-date lattice data, and showcase the maximal degree of supercooling that can be attained in this model.
Thereafter, in Sec.~\ref{sec:effective action} we summarize the calculation of the effective action, providing the computational details in App.~\ref{sec:effective tunnelling action}. In particular, we provide an estimate of the kinetic term of the action, which we use to compute the bubble nucleation rate.
In Sec.~\ref{sec:surface tension} we test our effective action by estimating the confined/deconfined surface tension, and compare it to its lattice counterpart.
Section.~\ref{sec:Bubblenuc} studies bubble nucleation using our effective action,
while in Sec.~\ref{sec:PTGWs} we compute the relevant phase transition parameters and the GW signal.
Finally, we will discuss our results and some prospects for future work in Sec.~\ref{sec:Conclusion}.

\section{Cosmology of Dark Yang-Mills Sectors}\label{sec:YMCosmo}
The main focus of this paper is to investigate the phase transition dynamics of $\SU{N_c}$ dark sectors using holographic methods. Let us nevertheless first describe how this setup could be embedded in a realistic scenario and sketch its cosmic history~\cite{Acharya:2017szw, Halverson:2018olu}.

We consider a pure-glue $\SU{N_c}$ dark sector with $N_c\geq 3$, and a dark confinement scale $\Lambda$. At temperatures above this scale, the theory consists of $N_c^2-1$ dark gluons with the usual Yang-Mills Lagrangian. This increases the degrees of freedom contributing to the total energy density of the universe significantly: 
\begin{align}
    g_{*} & = g_*^{\rm SM} + 2(N_c^2-1) \left(\frac{T}{T_{\rm SM}}\right)^4\,,
\end{align}
where $T$ and $T_{\rm SM}$ are the temperatures of the dark sector and the standard model (SM), respectively, and $g_*^{\rm SM} \approx 106.75$ for temperatures above the scale of electroweak symmetry breaking, and drops to $\approx 10.75$ at the time of nucleosynthesis (BBN). Cosmological precision data (e.g. from the Planck satellite~\cite{Planck:2018vyg}) strictly constrain the amount of additional dark radiation that may be present during BBN or at CMB emission.

This leaves us with two options: either the dark sector is assumed to be cold, $T \ll T_{\rm SM}$, which would suppress any signatures of the phase transition happening there, or we allow for some weak interactions between the dark and visible sectors that keep them in thermal equilibrium, and allow a transfer of entropy from the dark to the visible sector after the phase transition completes. We focus on the second possibility, and therefore take $T = T_{\rm SM}$ for the rest of this work. 

At $T<\Lambda$, the dark gluons become confined into dark glueballs with masses $m_\mathrm{GB} \gtrsim 5\Lambda$ ~\cite{Juknevich:2009ji, Athenodorou:2021qvs, Bishara:2024rtp}. In the absence of other interactions, this would result in a gas of non-relativistic glueballs with a highly non-thermal distribution -- due to the large mass, the glueballs' equilibrium abundance is already strongly Boltzmann-suppressed at the time of the phase transition. Since they redshift slower than radiation, these glueballs would eventually come to dominate the energy density of the universe, which is in conflict with observations. This problem is again easily avoided if we allow for small portal couplings that maintain thermal equilibrium and through which all glueballs may decay safely before the onset of BBN. See e.g. Refs.~\cite{Juknevich:2009gg, Curtin:2022tou, Batz:2023zef} for more details on how to achieve this, and Refs.~\cite{Soni:2017nlm, Yamada:2023thl, McKeen:2024trt} for some related ideas. 

In the context of phase transitions, there are other relevant scales, namely the duration of the phase transition, and the thickness of the bubble walls. For simplicity, we will assume that the portal interactions are sufficiently fast such that the assumption of local thermal equilibrium is valid also inside the bubble walls. The interesting phenomena that can arise if this is not the case were, for example, studied in Refs.~\cite{Asadi:2022vkc, Carenza:2022pjd, Dichtl:2023xqd, Carenza:2023eua}. 

To summarize, we assume that the dark sector evolves with temperature $T=T_{\rm SM}$ down to $T\approx \Lambda$. There the relativistic gluons are converted into a gas of non-relativistic glueballs which rapidly decay to SM particles, transferring the entropy stored in the dark sector to the SM. This also implies $\Lambda \gtrsim T_{\rm BBN} \sim 1~{\rm MeV}$. Starting with the next section, we switch to a 5-dimensional holographic description of pure Yang-Mills theory. There the temperature $T$, the number of dark colours $N_c$ and the dark confinement scale $\Lambda$ will reappear.

\section{Review of Improved Holographic QCD}\label{sec:IHQCDRev}

IHQCD is a 5-dimensional, bottom-up, holographic construction that, with an appropriately chosen dilaton potential, reproduces qualitative and quantitative features of QCD (both in the gluon and the meson sector).

The physics is derived by solving the Einstein and Klein-Gordon equations for the metric and the dilaton field, so that the action is on-shell, and depends only on the form of the dilaton potential $V(\Phi)$. The potential has no extrema, and solutions have a non-trivial field profile along the fifth-dimensional coordinate $r$.

Unlike other 5D holographic scenarios such as the Randall-Sundrum model, or the early IR wall constructions, IHQCD has no UV/IR branes and no hard IR boundary. Instead, as in other soft-wall models \cite{Karch:2006pv,Erlich:2005qh}, the dilaton smoothly caps off the bulk so that no mode can extend deep in the IR. This is achieved by letting the field diverge in controlled manner at $r\to\infty$. In this way, the model can reproduce the expected Regge trajectories for glueballs and their typical $m_n^2\sim n$ behaviour. 

The metric flows to AdS logarithmically in the UV, reproducing the behaviour of the YM RG flow. Similarly, the dilaton diverges logarithmically at the UV boundary $r\to0$.
Conformal invariance is broken by a non-zero trace of the stress tensor, allowing the calculation of the bulk viscosity~\cite{Gubser:2008yx, Gubser:2008sz, Gursoy:2009kk} and other phenomenologically relevant quantities.

In the rest of this section, we give an overview of the main results of IHQCD that are necessary for our discussion. Most formulas and some details on the numerical strategy are discussed in App.~\ref{sec:IHQCD detailed}. We refer to the original work, in particular Ref.~\cite{Gursoy:2008za}, for derivations and further discussions.

\subsection{Model Definition}

We start from the action
\begin{equation}
    \mathcal{S}=-M_{Pl}^3N_c^2\int_{\mathcal{M}} d^5x \sqrt{g}\left[R-\frac{4}{3}(\partial\Phi)^2 + V(\Phi)\right] + 2M_{Pl}^3N_c^2\int_{\partial\mathcal{M}}d^4x \sqrt{h}\mathcal{K}
\end{equation}
where $\Phi$ is the dilaton field, which we will often trade for its exponential $\lambda \equiv \exp\Phi > 0$. The last piece is the Gibbons-Hawking-York boundary term, $\mathcal{K}$ being the extrinsic curvature. A counterterm action must be added for a finite result.
In the holographic dictionary, the fifth-dimensional coordinate $r$ corresponds to the RG scale of the 4D theory, while the energy scale is identified with the scale factor $b(r)$ in the metric.
For suitable choices of the potential, the dilaton is monotonically growing with $r$, so that it is more convenient to use $\Phi$ or $\lambda$ as the coordinate along the fifth dimension. This choice is also known as Gubser gauge. 

The properties of the model are derived once a potential is defined. In the UV, it must have a power-law expansion, with coefficients obtained from the YM $\beta$-function, and approach a constant value to have an asymptotically AdS geometry. In the IR the potential must scale as $V(\lambda)\simeq \lambda^{4/3}(\log\lambda)^{1/2}$. This guarantees confinement (signalled by an area-law for the Wilson loop), the existence of a mass gap, that the glueball spectrum is linear $m_n^2\sim n$, and that the singularity at infinity is screened and does not require any additional boundary conditions.
In principle, any interpolating function would work, and we consider the ansatz~\cite{Gursoy:2009jd}
\begin{equation}
    V(\lambda) = \frac{12}{\ell^2} \left\{ 1 + V_0\lambda + V_1 \lambda^{4/3} \left[\log(1+V_2\lambda^{4/3}+V_3\lambda^2)\right]^{1/2} \right\} \,.
\end{equation}
Here $\ell$ is the AdS length, which fixes the units of energy and does not enter dimensionless physical quantities like the ratios $F/T^4$ in which we will be interested in this paper.
The parameters $V_0$ and $V_2$ are fixed by the YM $\beta$ function as discussed in App.~\ref{sec:IHQCD detailed}, while $V_1$, $V_3$ are free and can be varied to fit the desired YM thermodynamics.

\medskip

At finite temperature, compactifying the time dimension on a circle of length $1/T$, the gravity theory possesses two types of solutions:
\begin{description}
    \item[Thermal gas solution:]
    \begin{equation}\label{eq:TG metric}
        ds^2 = b_0^2(r) (dr^2 + dt^2 +d\vec x^2) \,, \quad \lambda_0(r)\,, \qquad r\in(0,\infty)
    \end{equation}
    This solution describes a thermal excitation above the vacuum, from which it inherits properties of confinement, glueball spectrum, etc. This continuously connects to the unique solution at $T=0$. Importantly, the functions $b_0(r),\lambda_0(r)$ have no temperature dependence.
    That this solution describes the confined phase can be read off from the Polyakov loop. Its vev is computed as $\langle\mathcal{P}\rangle\sim e^{-S}$, $S$ being here the worldsheet Nambu-Goto action of a string wrapped around the time circle at fixed $\vec x$. The worldsheet extends along the fifth dimension parametrized by $r$.
    In the Thermal Gas (TG) metric~\eqref{eq:TG metric} the time circle has proper length $\beta\,b_0(r)\lambda_0^{2/3}(r)$ and never shrinks to zero, so the worldsheet cannot end and extends to $r\to\infty$.
    The action integral $S\sim\int^\infty_0 dr b^2_0(r) \lambda_0(r)^{4/3}$ is infinite because $b_0(r)\lambda_0^{2/3}(r)$ has a minimum at finite $r$~\cite{Gursoy:2007er}, resulting in a vanishing $\langle\mathcal{P}\rangle$.
    
    \item[Black hole solutions:]
    \begin{equation}\label{eq:BH metric}
        ds^2 = b^2(r) \left(\frac{dr^2}{f(r)} + f(r) dt^2 +d\vec x^2\right) \,, \quad \lambda(r)\,, \qquad r\in(0,r_h)
    \end{equation}
    where
    \begin{equation}
        f(0)=1 \,,\qquad f(r_h)=0\,,\qquad \dot f(r_h)<0 \,.
    \end{equation}
    These Black Hole (BH) solutions are characterized by the presence of a horizon at finite $r_h$, thus corresponding to a deconfined phase, since the confining string tension is proportional to $\min_r\sqrt{g^s_{xx}(r)g^s_{tt}(r)} = 0$~\cite{Kinar:1998vq}, which vanishes at the horizon. Here, $g^s_{\mu\nu} = \lambda^{4/3} g_{\mu\nu}$ is the string frame metric. In parallel, one notices that the Polyakov loop vev $\langle\mathcal{P}\rangle$ does not vanish, contrary to the thermal gas case above, because the fifth dimension is cut at $r=r_h$, where the worldsheet closes smoothly and the time circle shrinks, so that the action of the string is finite. In this sense, the horizon is precisely the five-dimensional realization of the non-zero Polyakov loop, and thus of deconfinement.
    A numerical estimate of the Polyakov loop in IHQCD was, to the best of our knowledge, missing in the literature \cite{Noronha:2009ud}. We show our result for $\langle\mathcal{P}\rangle(T)$ and the comparison with lattice data in Fig.~\ref{fig:Polyakov Loop} in App.~\ref{sec:polyakov_loop}.
    
    Regularity of the solution at the horizon implies that
    \begin{equation}\label{eq:T=Th}
        T = T_h \equiv \frac{|\dot f(r_h)|}{4\pi} \,.
    \end{equation}
    Equation~(\ref{eq:T=Th}) expresses the fact that, at equilibrium, the temperature must be equal to the Hawking temperature of the black hole. If this condition is violated, a conical singularity appears (see Sec.~\ref{sec:conical singularity}).
\end{description}

In both types of solutions, $\lambda(r)$ is a monotonic function of $r$, with $\lambda_0(r), \lambda(r)\to 0$ for $r\to 0$ and $\lambda_0\to\infty$ for $r\to \infty$. Hence, $\lambda$ can be used as the coordinate along the fifth dimension.
The black hole solution is specified by the value $\lambda_h\equiv\lambda(r_h)$ at the horizon. For any $\lambda_h$ (equivalently, $r_h$) there exists exactly one black hole solution with the same UV asymptotics as the zero temperature solution.

The equations of motion of the system are, in general, second order and redundant. A great simplification comes from defining the two scalar variables
\begin{equation}
    X(\lambda) = \frac{1}{3} \frac{d\log\lambda}{d \log b(\lambda)}\,,\qquad
    Y(\lambda)
    = \frac{1}{4} \frac{d\log f}{d\lambda} \left(\frac{d\log b(\lambda)}{d\lambda}\right)^{-1} \,.
\end{equation}
In terms of $X,Y$, the equations of motion simplify to a system of two first-order differential equations, replacing the set of Einstein and Klein-Gordon equations:
\begin{align}
    \lambda \frac{dX}{d\lambda} & = -\frac{4}{3}(1-X^2+Y)\left(1+\frac{3\lambda}{8X}\frac{d\log V}{d\lambda}\right) \, \label{eq:eom X}\\
    \lambda \frac{dY}{d\lambda} & = -\frac{4}{3}(1-X^2+Y) \frac{Y}{X} \, \label{eq:eom Y}
\end{align}
with boundary conditions set by demanding regularity in the far IR for the thermal gas solution, or at the horizon for the black hole one.
The thermal gas metric (confined phase) corresponds to the solution $X(\lambda)=X_0(\lambda)$, $Y(\lambda)=0$, while the solution $X(\lambda),Y(\lambda)\neq0$ describes the black hole metric (deconfined phase).
The metric functions $b_0(\lambda)$, $b(\lambda)$ and $f(\lambda)$, as well as the radius $r_0(\lambda)$, $r(\lambda)$, can be obtained as a combination of integrals of $X,Y$, see Eqs.~(\ref{eq:b0 lambda})-(\ref{eq:r lambda gursoy}).

\subsection{Thermodynamics of IHQCD}

We discuss here how thermodynamic potentials are obtained in IHQCD. We will mostly state the relevant results, referring the reader to the original literature, most notably Ref.~\cite{Gursoy:2008za}, for their derivation.

\subsubsection{Temperature}\label{sec:T}

Thermodynamic quantities such as the temperature, free energy, and entropy can be read from the metric.
In practice, it is enough to study the BH (deconfined) solution, as we will discuss below.

In the deconfined phase, the temperature can be read from the derivative of the blackening factor $f(r)$ at the horizon, using Eq.~(\ref{eq:T=Th}). When using the scalar variables $X,Y$, this can be simplified to
\begin{equation}
    T = \frac{\Lambda}{\pi} (\Lambda\ell)^3 \frac{\mathbf{Y_0}(\lambda_h)}{b^3(\lambda_h)} \,.
\end{equation}
The parameter $\Lambda$ is the only physical integration constant of the problem, and can be derived from the asymptotic behaviour of the scale factor, in the same way as the QCD scale is obtained from the perturbative YM $\beta$-function, see App.~\ref{sec:IHQCD detailed} for details.
Notice that $(\Lambda\ell)$ fixes the normalization of the scale factor $b(r)$ via Eq.~(\ref{eq:Lambda asymptotics}), hence $T$ is measured in units of $\Lambda$.

When working with the scalar variables $X,Y$, the exact value of $\Lambda$ is difficult to derive numerically. We circumvent this problem by only working with dimensionless combinations of the thermodynamic potentials, such as $F/T^4$ and $s/T^3$, in which the factors of $\Lambda$ cancel.
The quantity $\mathbf{Y_0}$ appears in the UV expansion of $Y(\lambda)$, and depends on the boundary condition $\lambda_h$:
\begin{equation}
    Y(\lambda) \approx \mathbf{Y_0} \, e^{-\frac{4}{b_0\lambda}}(b_0\lambda)^{-4b} \,.
\end{equation}

\begin{figure}
    \centering
    \includegraphics[height=5.4cm]{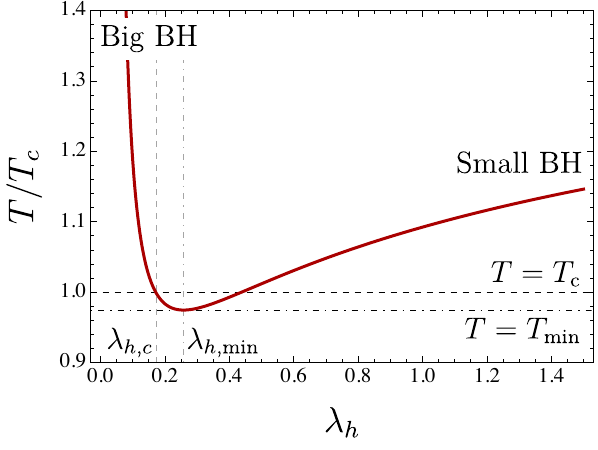}
    \caption{Temperature as a function of $\lambda_h$. We highlight the values corresponding to the critical and the minimal temperatures. The plot is obtained for the 3P parameter point.}
    \label{fig:T}
\end{figure}

As a function of $\lambda_h$, temperature is not a monotonic function, as seen in Fig.~\ref{fig:T}. It diverges for $\lambda_h\to0$ and $\lambda_h\to\infty$, and has a finite minimal value for some positive $\lambda_h^\mathrm{min}$.
Let us highlight two important consequences:
\begin{itemize}
    \item First, there exists a minimal temperature $T_\mathrm{min}$ below which the black hole solution does not exist. Hence, the deconfined phase cannot exist below this temperature. This prediction is not unique to IHQCD but is common to other holographic constructions. Its origin is in the backreaction of the dilaton field on the metric when solving the full Einstein equations, instead of simply assuming an ansatz for the metric. This behaviour was recently discussed in the context of Randall-Sundrum models as well~\cite{Agashe:2019lhy,Agashe:2020lfz,Mishra:2023kiu,Mishra:2024ehr,Agrawal:2025wvf,Ismail:2026tyb}. The existence of a minimal temperature implies that these models do not support an arbitrary amount of supercooling, which actually tends to be pretty small, as we will detail below in Sec.~\ref{sec:max supercooling}.
    \item At any temperature above $T_\mathrm{min}$, there exist two values of $\lambda_h$, i.e. two BH solutions. The branch at small $\lambda_h<\lambda_h^\mathrm{min}$ is called the \emph{big black hole branch} (BBH), because the scale factor at the horizon $b(\lambda_h)$, and thus the BH area, is larger. The second branch is the \emph{small black hole branch} (SBH), and is thermodynamically unstable, as can be seen from the specific heat being negative and the sound speed turning imaginary (see Fig.~\ref{fig:thermodynamics}).
\end{itemize}

\subsubsection{Entropy}

The entropy of the black hole phase is simply determined at thermal equilibrium from the area of the horizon:
\begin{equation}
    S = \frac{\mathcal{A}}{4 G_5} = 4\pi \, M_{Pl}^3 \, N_c^2 \, V_3 \, b^3(\lambda_h)\,,
\end{equation}
where $V_3$ is the volume of 3-space and $G_5$ is the 5D Newton constant. Below we will use the entropy density $s = S/V_3$.

\begin{figure}
    \centering
    \includegraphics[height=5.4cm]{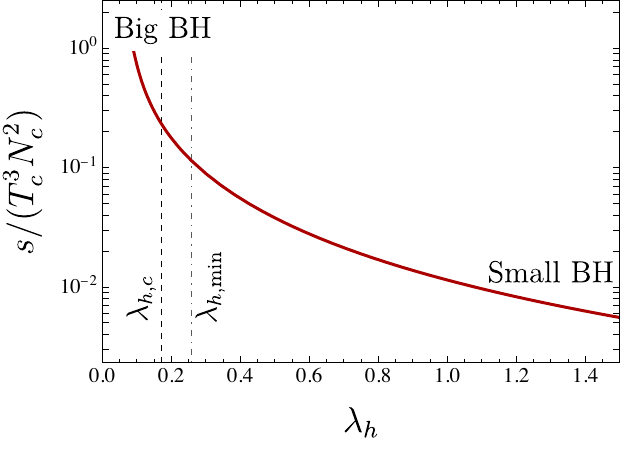}
    \hfill
    \includegraphics[height=5.4cm]{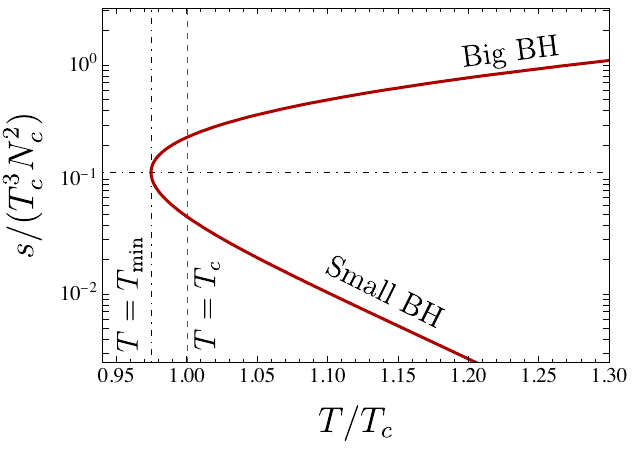}
    \caption{Entropy density $s$ as a function of $\lambda_h$ (left) and $T$ (right). We highlight the values corresponding to the critical and the minimal temperatures. The plot is obtained for the 3P parameter point.}
    \label{fig:S}
\end{figure}

The behaviour of $s$ in IHQCD is shown in Fig.~\ref{fig:S}.
Being proportional to $b^3(\lambda_h)$, the entropy is monotonically decreasing with $\lambda_h$. On the unstable SBH branch, lowering the temperature increases the entropy and vice-versa, as seen in the right panel, signalling the thermodynamic instability of the SBH branch.
On both BH branches the entropy scales with $N_c^2$, compatible with the expected behaviour at large $T$, where the system should resemble a conformal gas of $N_c^2-1$ gluons.

On the contrary, in the confined phase the entropy is expected to be suppressed by the absence of light degrees of freedom. This is reflected in the holographic picture by the entropy being exactly zero in the thermal gas limit of IHQCD.

The expectation at finite $N_c$ is that the entropy of the confined phase is small but non-zero, and it grows with $T$ up to a maximal temperature called the Hagedorn temperature $T_H$ \cite{Hagedorn:1965st}, above which the confined phase ceases to exist. At $T_H$ the confined phase merges with the unstable SBH branch \cite{Bigazzi:2022gal}, and the plot of the entropy has the S shape typical of first-order PTs.\footnote{In SU(3) YM theory $T_{H}$ is found to be a few percent above the critical temperature from lattice QCD~\cite{Meyer:2009tq, Trotti:2022knd, Bringoltz:2005xx}.} Given that the entropy of the confined phase exactly vanishes in our setup, we cannot, however, identify this quantity here.

\subsubsection{Free Energy}

The free energy is given by the Euclidean on-shell action, where on-shell means that it must be evaluated on a solution of the Einstein and Klein-Gordon equations (we will come back to this remark below).
The action is UV divergent, and it must be regularized. The simplest way is to consider a finite 3-space volume $V_3$ and impose a UV cut-off at $r=\epsilon$, with $\epsilon\to0$.
The free energy density $F$ is thus
\begin{equation}
    \beta \,F = \mathcal{S}^\epsilon / V_3
\end{equation}
where $\beta = 1/T$ and $\mathcal{S}^\epsilon$ is the regularized action, equal to 
\begin{equation}
    \mathcal{S}^\epsilon = \mathcal{S}_E^\epsilon + \mathcal{S}_{GH}^\epsilon + \mathcal{S}_\mathrm{ct}^\epsilon \,.
\end{equation}
In the above equation the first term is the Einstein-Hilbert contribution, the second is the Gibbons-Hawking one, and the third is the one from counterterms.

Performing the holographic renormalization of IHQCD to obtain the counterterms explicitly is not necessary in our setup, nor was it done in the original literature~\cite{Gursoy:2008za}. The confinement phase transition depends on the free energy \textit{difference} between the deconfined (BH) phase and the confined (TG) one. After proper regularization~\cite{Hawking:1995fd}, the difference is finite, because divergences only depend on the UV behaviour, which is the same up to finite multiplicative corrections.
Regularization proceeds as follows. The TG solution is first regularized with a UV cut-off at $r = \epsilon$. Then the BH is cut off at a position $\tilde\epsilon$ such that the value of $\lambda$ is the same on the two backgrounds, and the geometries look the same, meaning that the physical volume of 3-space and the physical length of the time circle (hence, the local temperature) are identical:
\begin{align}
    \lambda_0(\epsilon) & = \lambda(\tilde\epsilon) \,,\label{eq:lambda0lambda cutoff} \\
    V_3 \, b_0^3(\epsilon) & = \tilde V_3 \, b^3(\tilde\epsilon) \,,\label{eq:V3 cutoff}\\
    \beta \, b_0(\epsilon) & = \tilde\beta \, b(\tilde\epsilon) \, f(\tilde\epsilon)\,. \label{eq:beta cutoff}
\end{align}
The necessity of defining two different cutoffs $\epsilon,\tilde\epsilon$ descends from imposing~\eqref{eq:lambda0lambda cutoff} and requiring $\Lambda=\tilde\Lambda$, i.e. that the two metrics describe the same 4D theory.
Given the first cutoff $\epsilon$, $\tilde\epsilon$ differs at order $\epsilon^5(\log\epsilon\Lambda)^2$~\cite{Gursoy:2008za}:
\begin{equation}\label{eq:deltaepsilon}
    \delta\epsilon \equiv \tilde\epsilon - \epsilon = -\frac{45}{8}\frac{\mathcal{G}}{\ell^3} \epsilon^5 (\log \epsilon \Lambda)^2 \,.
\end{equation}
Here $\mathcal{G}$ is a constant, depending on $r_h$ only, that determines the difference between $b_0(r)$ and $b(r)$ in the UV, see Eqs.~\eqref{eq:b0 UV},~\eqref{eq:b UV}.
Notice that the assignment of $\epsilon,\tilde\epsilon$ to the BH/TG solution respectively is reversed here with respect to Ref.~\cite{Gursoy:2008za}, and thus the sign in Eq.~\eqref{eq:deltaepsilon} is the opposite.
The free energy difference is then defined as
\begin{equation}
    \beta \, F = \lim_{\epsilon\to0} \tilde{\mathcal{S}}_{\tilde\epsilon}^\mathrm{BH} - \mathcal{S}_\epsilon^\mathrm{TG}
\end{equation}
where, with a slight abuse of notation, we denoted with $F$ the free energy difference between the two phases.

\begin{figure}
    \centering
    \includegraphics[height=5.4cm]{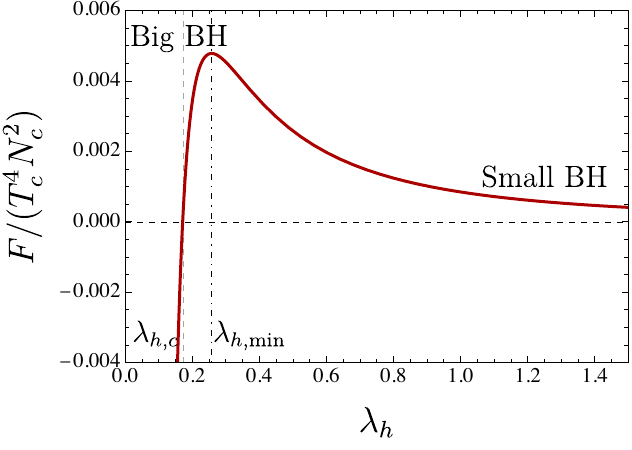}
    \hfill
    \includegraphics[height=5.4cm]{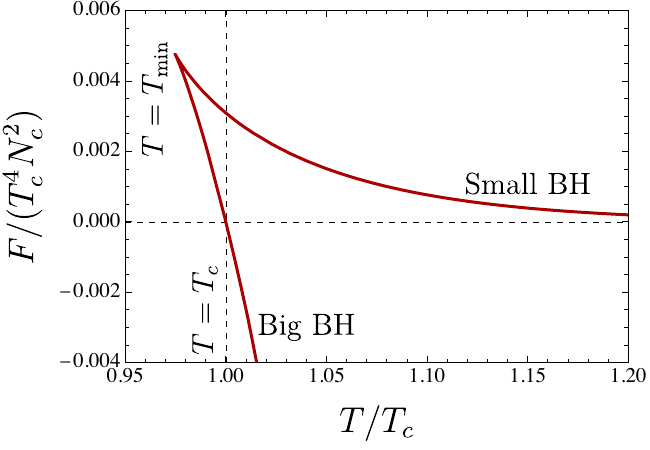}
    \caption{Free energy difference of $F$ as a function of $\lambda_h$ (left) and $T$ (right). We highlight the values corresponding to the critical and the minimal temperatures. The plot is obtained for the 3P parameter point.}
    \label{fig:F}
\end{figure}

The most convenient way of obtaining the free energy when working with the variables $X(\lambda),Y(\lambda)$ is to use thermodynamics.
Since the entropy, in the large $N_c$ limit, is zero in the TG phase, one can use
\begin{equation}\label{eq:S=-dF/dT}
    s_\mathrm{BH} = - \frac{d F}{d T}
\end{equation}
which can be integrated along both black hole branches to give
\begin{equation}\label{eq:free energy}
    F (\lambda_h)= - \int_{+\infty}^{\lambda_h} s \, dT = - \int_{+\infty}^{\lambda_h} s \, T \frac{d\log T}{d\lambda_h} \, d\lambda_h
\end{equation}
Numerically, it is convenient to first compute $T(\lambda_h)$ and find the minimal temperature $T_\mathrm{min}$, and then divide Eq.~(\ref{eq:free energy}) by $T_\mathrm{min}^4$.
The behaviour of $F$ is shown in Fig.~\ref{fig:F}.

A remarkable fact encoded in Eq.~(\ref{eq:free energy}) is that the free energy, and thus the entire thermodynamics of the system, can be obtained from the area of the BH horizon. The big BH is not sufficient, though: the information about the unstable small BH branch is necessary to know the integration constant in the free energy integral.

Below a critical value $\lambda_{h,c}$, the free energy of the big BH phase is smaller than that of the thermal gas, i.e. $F<0$. This only happens along the big BH branch, while small BH solutions have $F>0$. The picture from the thermodynamic point of view is thus clear: at very large temperature $T>T_c$, there are three solutions to the Einstein equations: a big and a small black hole, and a thermal gas with no horizon. The partition function is dominated by the big BH, which has the smallest free energy. At $T=T_c$, the thermal gas becomes energetically favoured, and the system is expected to tunnel, with a first-order phase transition. The PT has to complete before the system cools down below $T_\mathrm{min}$, at which point the BH ceases to be metastable, and the PT proceeds via spinodal instability.
The small BH is instead always thermodynamically unstable. When discussing tunnelling in Sec.~\ref{sec:Bubblenuc}, we will show that the latter corresponds to the maximum of the effective potential, and it acts as an instanton for the tunnelling process in the language of Hawking-Page PT.

\subsubsection{Other Thermodynamical Quantities}

\begin{figure}
    \centering
    \includegraphics[height=5.5cm]{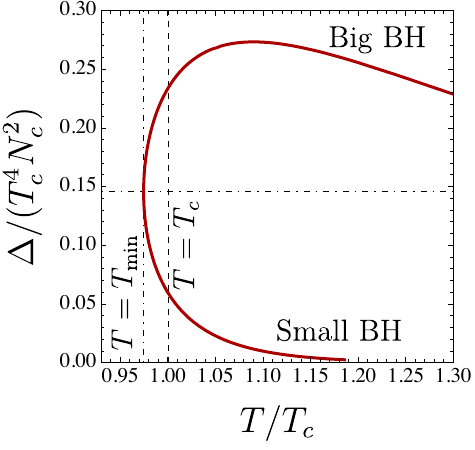}
    \includegraphics[height=5.5cm]{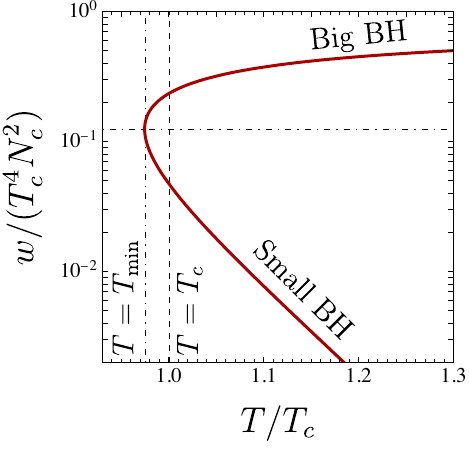}\\
    \includegraphics[height=5.5cm]{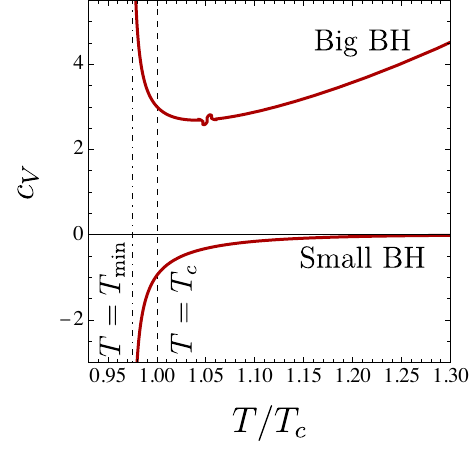}
    \includegraphics[height=5.5cm]{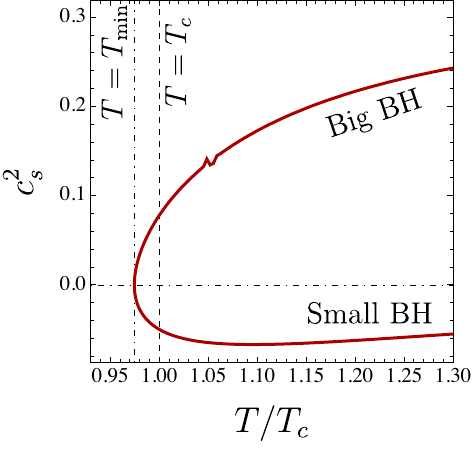}
    \caption{Trace anomaly, enthalpy density, specific heat and sound speed in the deconfined (BH) phase, for the 3P benchmark.}
    \label{fig:thermodynamics}
\end{figure}

Thermodynamical relations are used to derive the other properties of the plasma. The pressure, energy density, trace anomaly and enthalpy density are obtained as
\begin{equation}
    P = - F \,, \qquad \rho =  F + TS \,, \qquad \Delta \equiv \langle T^\mu_\mu\rangle = \rho-3P \,, \qquad w = TS \,,    
\end{equation}
where, as for the definition of $F$, a difference between the deconfined and confined phases, at fixed temperature, is intended.
The specific heat and the sound speed are defined as
\begin{equation}
    c_V= \frac{\partial\rho}{\partial T}\,, \qquad c_{s}^{2}= \left(\frac{\partial P}{\partial \rho}\right)_S = \frac{s}{c_V} \,,
\end{equation}
and can be obtained from the UV asymptotics using~\cite{Gursoy:2008za}
\begin{equation}
    \frac{1}{c_s^{2}} = \frac{d\log\mathbf{Y_0}}{d\log T} - 1
\end{equation}
and deriving $c_V$ from that.
Figure~\ref{fig:thermodynamics} shows that, along the SBH branch, the specific heat is negative, and the sound speed imaginary, signalling once more that this solution is thermodynamically unstable. The evolution of the small BH branch and its implications for PT phenomenology were recently discussed in Refs.~\cite{Yaffe:2017axl, Bea:2021zol}.

\section{Quark-Gluon Plasma Thermodynamics and Lattice Observables}

\subsection{Comparison to Lattice Data}\label{sec:QGPLat}

In this section we elaborate on how we use thermodynamic observables to find the best-fit values of the free parameters of the model $\{V_1,V_3\}$, by comparing the IHQCD results with those obtained on the lattice. For a rigorous introduction to lattice gauge theory and how its observables are constructed we refer the reader to Refs.~\cite{Kogut:1982ds, Greensite:2003bk, Brambilla:2014jmp, Shuryak:2018fjr}.

Close to confinement, the free energy (hence the pressure) of the Quark-Gluon Plasma (QGP) increases steeply from approximately zero in the confined phase, and approaches the Stefan-Boltzmann limit of a free gas $P_\mathrm{SB}(N_c) = \pi^2 N_c^2/45$ (for $N_c\gg1)$.
The entropy density has a similar behaviour, although with a different normalization. This can be understood since the number of relativistic degrees of freedom scales as $N_c^0$ in the confined phase and as $N_c^2-1\simeq N_c^2$ for the QGP.

Lattice calculations of the thermodynamic potentials in the range $1\lesssim T/T_c\lesssim 2.6$ are presented in Ref.~\cite{Caselle:2018kap} for an $\SU{3}$ Yang-Mills theory, and in Ref.~\cite{Panero:2009tv} for $\SU{8}$.
Table 2 of Ref.~\cite{Caselle:2018kap} shows results and absolute uncertainties for various potentials normalized to powers of the temperature $T$, namely the pressure $P/T^4$, the trace of the energy-momentum tensor $\Delta/T^4$, the energy density $\rho/T^4$ and the entropy density $s/T^3$, as a function of $T/T_c$.
The analogous data for $\SU{8}$ are presented as plots in Ref.~\cite{Panero:2009tv}. Results are extrapolated to the continuum limit and are normalized to the Stefan-Boltzmann limit of the pressure $P_\mathrm{SB}(N_c)$.

We perform a minimal $\chi^2$ fit of lattice data letting $V_1,V_3$ vary in the ranges $V_1\in [1,100]$ and $V_3\in[10,2500]$.
For $\SU{3}$, Ref.~\cite{Caselle:2018kap} provides errors that we can use for evaluating the $\chi^2$. Instead, in the $\SU{8}$ case we were not able to read the error bars directly from the plots. We thus assumed they are all equal, factoring out their size from the determination of the best-fit point.
We choose to focus on two quantities, the pressure $P$ and the trace anomaly $\Delta$, that are the ones directly related to the phase transition ($P=-F$ relates to the free energy, while $\Delta$ enters the PT strength parameter $\alpha$). Additionally, we looked for a combined best-fit point by summing over both data sets in the $\chi^2$ sum. Technically speaking, this is not correct in the $\SU{8}$ case, in which we do not know the size of the errors.

\begin{figure}
    \centering
    \includegraphics[width=\linewidth]{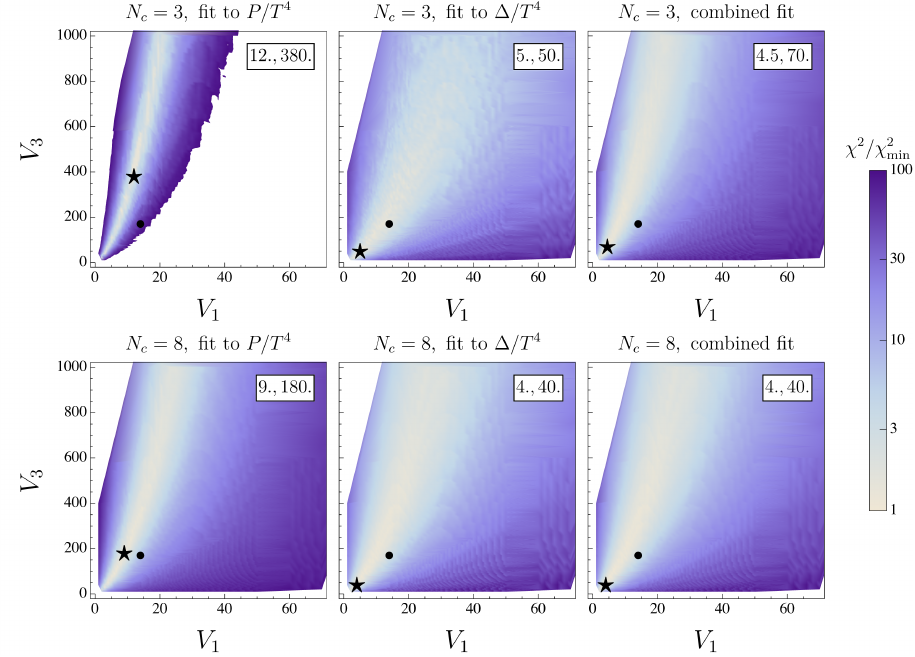}
    \caption{$\chi^2$ fit to thermodynamics data for $\SU{3}$~\cite{Caselle:2018kap} and $\SU{8}$~\cite{Panero:2009tv}. The star represents, in each plot, the best-fit values of $\{V_1,V_3\}$. The numerical values are reported in the panel inside each plot. The black dot represents, for comparison, the benchmark point $\{14,170\}$ of Ref.~\cite{Gursoy:2009jd}.}
    \label{fig:chi2 results}
\end{figure}

Figure~\ref{fig:chi2 results} illustrates the result of the $\chi^2$ analysis.
We indicate with a star the best-fit point for each case. For comparison, we also show with a black dot the benchmark point presented in Sec.~5 of Ref.~\cite{Gursoy:2009jd}, which was obtained by matching the latent heat and pressure to the lattice results of Ref.~\cite{Boyd:1996bx} at a fixed temperature $T=2T_c$. The difference from our best-fit points comes from both our use of updated lattice data, and from the use of a $\chi^2$ fit instead of matching at a fixed temperature.
The agreement of the best-fit results with the lattice is good, although not at the level of the small uncertainties in the lattice data, and the obtained $\chi^2$ is always pretty large. For this reason, we do not show the value but normalize our results to the best-fit point.
Each observable is best fitted by a different choice of $V_1,V_3$. In the remainder of the paper, we present results for each benchmark in Tab.~\ref{tab:best fit}, which we label as
\begin{align*}
    3\mathrm{P},\quad 3\Delta,\quad \mathrm{3C},\quad 8\mathrm{P},\quad 8\Delta,\quad \mathrm{G}
\end{align*}
where we excluded 8C because, at our level of precision, it is the same as $8\Delta$.
The distance between these points is larger than the statistical and numerical uncertainties, which we therefore chose to neglect. Similarly, the span in the values of phase transition parameters varying $\{V_1,V_3\}$ is a measure of the uncertainty in our results, and is larger than the statistical and numerical uncertainties on each of them.

\begin{figure}
    \centering
    
    \includegraphics[width=.85\textwidth]{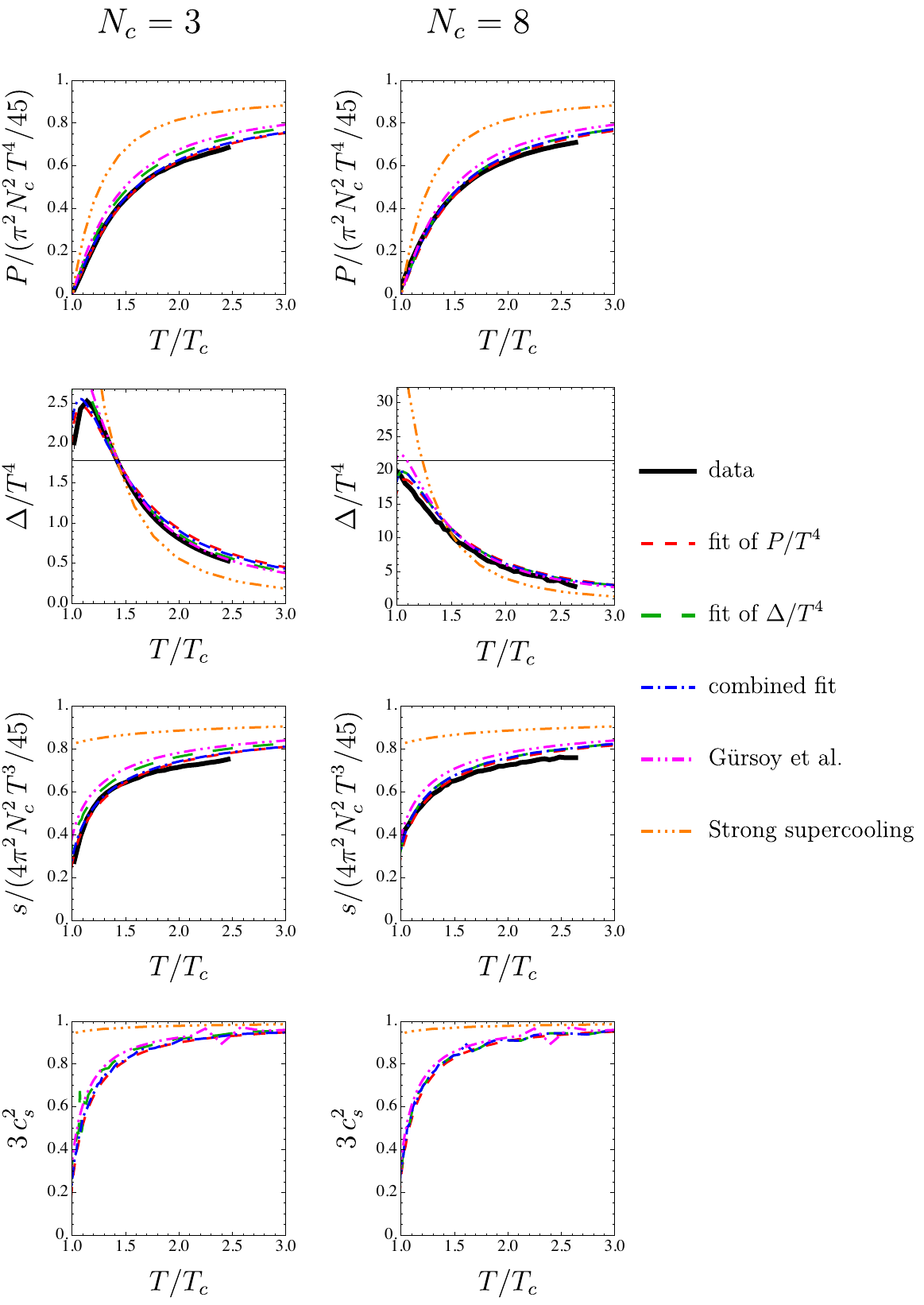}
    \caption{Comparison of lattice data (shown in black, error bars not visible) with the results from improved holographic QCD. We compare our best-fit points $\{V_1,V_3\}$ with the one from G\"ursoy et al.~\cite{Gursoy:2009jd} and one with very large $V_1$ and small $V_3$, leading to large supercooling as discussed in Sec.~\ref{sec:max supercooling}. The black horizontal line in the plot of $\Delta/T^4$ represents the latent heat $L_h/T_c^4$ extracted from lattice data using $L_h = s(T_c) T_c$. The curve of $\Delta/T^4$ should approach this value for $T\to T_c^+$.}
    \label{fig:best fit thermodynamics}
\end{figure}

Figure~\ref{fig:best fit thermodynamics} shows a comparison of the computed thermodynamic functions with the corresponding lattice data, including $P/T^4$, $\Delta/T^4$, the entropy density $s/T^3$ and the squared sound speed $c_s^2$, for each of the best-fit points. We also show how the thermodynamics would look like for a parameter point leading to strong supercooling, as discussed in Sec.~\ref{sec:max supercooling} below.

The plots of Fig.~\ref{fig:chi2 results} show the existence of an almost flat direction in the parameter space $V_1,V_3$ when pressure and trace lattice data are analysed.  We suspect this degeneracy is not lifted by combining the fit with other data, given the overall goodness of the fit on other data in Fig.~\ref{fig:best fit thermodynamics}. Interestingly, a comparison of $N_c=3,8$ shows that the best fit depends more strongly on the variable included in the fit than on the number of colours.

\begin{table}[t]
    \centering
    \begin{tabular}{cc|c|c|c|c}
        $N_c$ & fit on & label & $V_1$ & $V_3$ & $(T_c-T_\mathrm{min})/T_c$ \\
        \hline
        & P & 3P & 12 & 380 & 0.025 \\
        3 & $\Delta$ & $3\Delta$ & 5 & 50 & 0.032 \\
        & combined & 3C & 4.5 & 70 & 0.027 \\
        \hline
        & P & 8P & 9 & 180 & 0.028 \\
        8 & $\Delta$ & $8\Delta$ & 4 & 40 & 0.031 \\
        & combined & 8C & 4 & 40 & 0.031 \\
        \hline
        \multicolumn{2}{c|}{G\"ursoy et al.~\cite{Gursoy:2009jd}} & G & 14 & 170 & 0.037 \\
        \hline
        \multicolumn{2}{c|}{large supercooling} & SC & 200 & 0.1 & 0.45
    \end{tabular}
    \caption{Best-fit values of $\{V_1, V_3\}$ for different data sets, and the corresponding maximal supercooling $(T_c-T_\mathrm{min})/T_c$. The last point is an example of strong supercooling, discussed in Sec.~\ref{sec:max supercooling}.}
    \label{tab:best fit}
\end{table}

\clearpage

\subsection{Maximal Supercooling from Confining Gauge Theories}\label{sec:max supercooling}

A relevant question about the thermodynamics of confining gauge theories is what the maximal amount of supercooling is within the metastable phase. This is of crucial importance when discussing the cosmology of these models and the impact of the phase transition on GWs.
We quantify the maximal degree of supercooling with the parameter $\epsilon = (T_c-T_\mathrm{min})/T_c$. This does not coincide with the actual supercooling realized in cosmology, which depends on the nucleation temperature, but gives an estimate of the possible range.

The existence of a minimal temperature is unavoidable in IHQCD, and after fitting on lattice observables we find $\epsilon\approx 0.03$, as reported in Tab.~\ref{tab:best fit}. In recent literature about Yang-Mills theory, the maximal supercooling was computed to be $\epsilon \approx 0.008$ in Ref.~\cite{Huber:2025qbl}, studying a Polyakov loop model, or $\epsilon \approx 0.08$ in Ref.~\cite{Agrawal:2025xul}, discussing a softly broken SUSY YM.
Moreover, it was recently shown that Randall-Sundrum models feature a minimal temperature as well, when the back-reaction of the Goldberger-Wise field on the metric is taken into account~\cite{Mishra:2024ehr, Ismail:2026tyb}. 
In other models describing a deconfined-to-deconfined FOPT, see, for instance, Refs.~\cite{Gubser:2008ny, Bea:2021zsu, Ares:2021nap, Ares:2021ntv, Hoyos:2026eoq}, the degree of supercooling is also generally small due to the presence of a minimal temperature close to $T_{c}$. In contrast, Ref.~\cite{Ares:2020lbt}, by an appropriate choice of the dilaton potential parameters, can push the maximal amount of supercooling all the way to one, i.e. $T_\mathrm{min}\to 0$, in a setup that describes a deconfined to deconfined transition.

\begin{figure}
    \centering
    \includegraphics[height=0.4\linewidth]{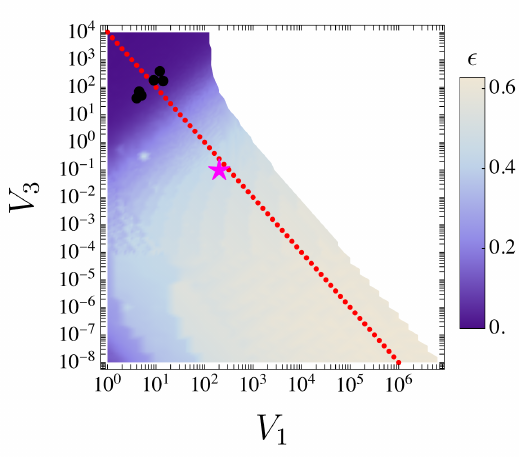}
    \includegraphics[height=0.4\linewidth]{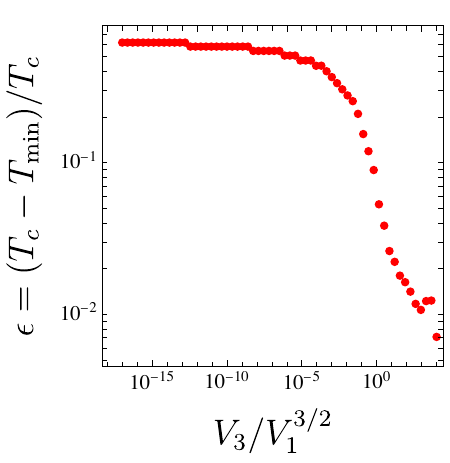}
    \caption{\textit{Left}: Maximal possible supercooling $\epsilon = (T_c-T_\mathrm{min})/T_c$. We highlight with black dots the best-fit points of Sec.~\ref{sec:QGPLat}. The magenta star is a point with large supercooling labelled SC in Tab.~\ref{tab:best fit}, with $\epsilon\approx 0.45$. The red dots correspond to the ones shown in the right panel.
    In the white masked region (top-right corner) $T_c$ corresponds to $\lambda_h < 0.01$, outside our numerical reach.
    \textit{Right}: Maximal supercooling $\epsilon$ as a function of $V_3/V_1^{3/2}$, along the red line in the left panel. The value saturates at a maximal value $\epsilon_\mathrm{max}\simeq 0.62$.}
    \label{fig:DeltaTscan}
\end{figure}

We plot in Fig.~\ref{fig:DeltaTscan} the value of $\epsilon$ as a function of $\{V_1,V_3\}$. Large supercooling is obtained for large $V_1$ and small $V_3$. The left panel displays a plateau for $V_3/V_1^{3/2}\lesssim 10^{-5}$, in which $\epsilon$ is a function of $V_3/V_1^{3/2}$. We see numerically that $\epsilon$ asymptotes to $\epsilon_\mathrm{max}\simeq 0.62$ for $V_3/V_1^{3/2}\to0$.

\begin{figure}
    \centering
    \includegraphics[height=5cm]{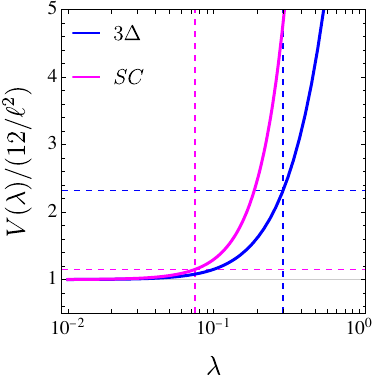}
    \includegraphics[height=5cm]{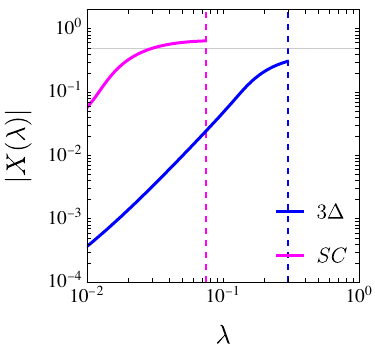}
    \includegraphics[height=5cm]{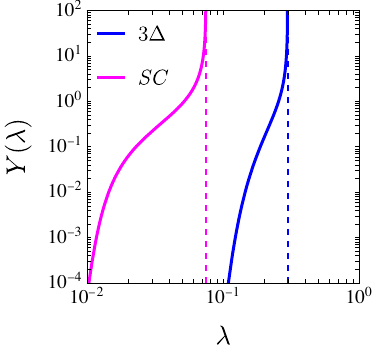}
    \caption{Dilaton potential (\textit{Left}) and solution of the equations of motion (\textit{Center} and \textit{Right}) for the two choices of the potential parameter $3\Delta$ and SC. The dashed line indicates the horizon value $\lambda_{h,c}$.
    }
    \label{fig:V Y X SC}
\end{figure}
The reason why supercooling is achieved for large $V_1$ and small $V_3$ can be traced back to the behaviour of $Y(\lambda)$ in Fig.~\ref{fig:V Y X SC}. On the BH solution, $Y(\lambda)\to0$ more than exponentially fast in the UV, and it diverges at the horizon. This is what really distinguishes the BH from the TG solution, that has $Y(\lambda) = 0$ identically. For the SC benchmark point and, in general, for large $V_1$ and small $V_3$, the solution to the equation of motion is such that the horizon appears at small $\lambda_{h,c}$, where the potential goes to the constant limit $V(0) = 12/\ell^2$.

In other words, while it remains true that the horizon breaks conformal invariance, the geometry leading to supercooling is closer to a pure AdS-Schwarzschild BH, with a logarithmically running dilaton.%
\footnote{More details about this type of geometry can be found in Sec. 5.1 of Ref.~\cite{Gursoy:2008za}.}
In this limit, it is expected that the thermodynamics resembles that of a gas of free gluons~\cite{Gursoy:2008za}, where the free energy is approximated by the Stefan-Boltzmann formula. This behaviour is consistent with Fig.~\ref{fig:best fit thermodynamics}: the line corresponding to strong supercooling asymptotes to the free gas limit faster than all the others at $T>T_c$.

The maximal amount of supercooling for the confining phase transition in holography was estimated in Ref.~\cite{Agrawal:2026kck} to be related to the speed of sound at $T_c$: $\epsilon \approx c_s^2(T_c)/2$, at first order in $1/D$, with $D$ being the number of space-time dimensions. We compared this formula with our result, finding an agreement at $\mathcal{O}(1)$.

To conclude, we stress that $\{V_1,V_3\}$ are not free parameters of the 4D Yang-Mills theory. Thus the exact dual interpretation of the model away from the region that fits SU($N_c$) thermodynamics is unclear. 
Therefore, the results above should not be taken as an indication that pure SU(N) theory may experience strong supercooling.

\section{Effective Action}\label{sec:effective action}

Computing the nucleation rate of bubbles of the confined phase in the holographic setup is an open issue~\cite{Witten:2024upt}. The simplest approach to this problem relies on defining an order parameter and the corresponding effective action.
The natural order parameter for the confinement PT in Yang-Mills theory is the vev of the Polyakov loop. In the holographic setup, this is replaced by the horizon position $\lambda_h$, which is the most direct way of labelling the solutions of the Einstein-dilaton equations, and in terms of which the Polyakov loop can be calculated as a function $\langle\mathcal{P}\rangle(\lambda_h)$. We discuss the Polyakov loop more in detail in App~\ref{sec:polyakov_loop}.

Following the procedure described in Refs.~\cite{Creminelli:2001th, Bigazzi:2020phm}, sometimes referred to as the landscape approach~\cite{Carlip:1993sa, Solodukhin:1994yz, Wei:2015iwa, Li:2020khm, Wei:2021vdx}, we let $\lambda_h$ vary freely, keeping $T$ fixed.
This choice violates the condition $T=T_h$ at the BH horizon, introducing a conical singularity ~\cite{Carlip:1993sa, Solodukhin:1994yz, Frolov:1995xe} which needs to be regularized and included in the effective potential. This derivation is described in detail in App.~\ref{sec:conical singularity}.

\begin{figure}
    \centering
    \includegraphics[width=.4\textwidth]{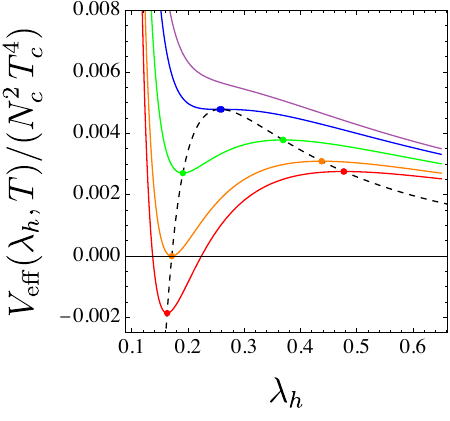}
    \includegraphics[width=.4\textwidth]{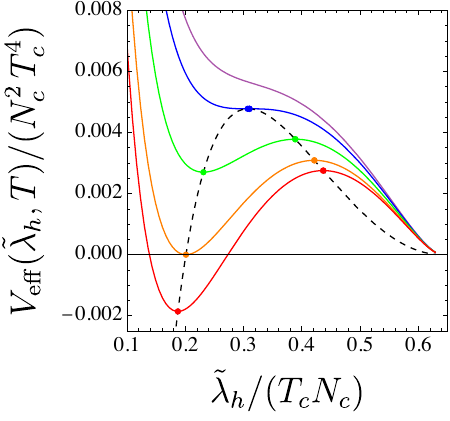}
    \caption{Effective potential as a function of $\lambda_h$ (left) and of the canonically normalized field $\tilde\lambda_h$ (right), obtained for the 3P benchmark. We show in colour the evolution of $V_\mathrm{eff}$ as the temperature is lowered from above $T_c$ \textit{(red, bottom line)} to below $T_\mathrm{min}$ \textit{(purple, top line)}. The black dashed line represents the free energy $F$ as a function of $\lambda_h$, for $T=T_h$. It correctly crosses the curves of $V_\mathrm{eff}$ at the values of $\lambda_h$ corresponding with the two BH solutions. For each line, the BBH solution is a minimum of $V_\mathrm{eff}$, while the SBH is a local maximum.}
    \label{fig:Veff}
\end{figure}

The effective potential is thus composed of two terms. The first is the free energy obtained in Eq.~\eqref{eq:free energy}, which was defined as the action evaluated on the black hole solution, minus that of the thermal gas with the same temperature $T$. The second term comes from the regularized conical singularity. We obtain
\begin{equation}
    \frac{V_\mathrm{eff}(\lambda_h,T)}{T_c^4 N_c^2} = \frac{F(\lambda_h)}{T_c^4 N_c^2} - 4 \pi M_{Pl}^3 \frac{T}{T_c} \left(\frac{b(\lambda_h)}{T_c}\right)^3 \left( 1 - \frac{T_h}{T} \right) = \frac{1}{T_c^4 N_c^2} \left[F(\lambda_h) - s(\lambda_h) T \left(1-\frac{T_h}{T}\right)\right]\,,
\end{equation}
where, as usual, we normalized quantities with the right power of $T_c$ for improving the numerical stability of the result.
We plot $V_\mathrm{eff}$ and show how it varies with temperature in Fig.~\ref{fig:Veff}.

Interestingly, writing $F + s T_h = \rho(\lambda_h)$, $V_\mathrm{eff}$ can be interpreted as the off-shell free energy $\rho(\lambda_h) - Ts(\lambda_h)$. In this form, it is clear that
\begin{equation}
    \frac{\partial V_\mathrm{eff}(\lambda_h,T)}{\partial \lambda_h} = (T_h-T) s'(\lambda_h)
\end{equation}
which explains why the big BH and small BH correspond to the stationary points of $V_\mathrm{eff}$ in Fig.~\ref{fig:Veff}.

For computing the thermal tunnelling rate we need to deform the black brane horizon by promoting $\lambda_h$ to a function of 3-space coordinates $\lambda_h(\vec x)$.%
\footnote{In the BH hydrodynamics literature this is often employed in the fluid–gravity derivative expansion approach~\cite{Rangamani:2009xk}.}
This leads to additional terms in the action proportional to powers of $\lambda_h$ derivatives. The kinetic term is obtained as the leading term in this expansion.
In general, we can write it as
\begin{equation}
    \mathcal{S}_\mathrm{eff}^\mathrm{kin} = T_c^2 N_c^2 \int \de^4 x \, k(\lambda_h) \, (\vec\nabla \lambda_h)^2 \,,
\end{equation}
where a canonically normalized field would have $k = 1/(2\,T_c^2 N_c^2)$. In our case $\lambda_h$ is dimensionless, and $k$ must be dimensionless as well.
The non-trivial task is to determine the coefficient function $k$. In principle, this could be done in the following way.
The first step is to define a generalized ansatz for the BH metrics including first derivatives $\vec\nabla r_h$. This has to be done in a set of coordinates in which the conical singularity at the horizon is manifest. Then, the horizon position $r_h$ is promoted to a function of $\vec x$, and one transforms back to the ordinary coordinates of Eq.~\eqref{eq:BH metric}, now obtaining a metric that contains terms $\propto\vec\nabla r_h$.
Secondly, a similar metric for the TG solution is introduced, including derivative terms that need to be chosen such that Eqs.~\eqref{eq:V3 cutoff},~\eqref{eq:beta cutoff} are satisfied, and that the action difference is finite.
Finally, the action $\mathcal{S}^{BH}_\epsilon - \tilde{ \mathcal{S}}^{TG}_{\tilde\epsilon}$ is computed and the cutoff sent to zero.

While this procedure leads to a finite result for the RS and WSS models~\cite{Bigazzi:2020phm}, in IHQCD things are complicated by the lack of analytic solutions and by the logarithmic behaviour of the UV expansions, which are difficult to manipulate in a closed form.
For this reason, we were forced to propose only an ansatz for the kinetic term, which represents our best understanding of what the result of the above procedure should look like. While all details are described in App.~\ref{sec:conical singularity},~\ref{sec:kinetic term}, here we only state the result:
\begin{equation}\label{eq:kin}
    k(\lambda_h) = \left(\frac{T}{T_c}\right)^2 \left(\frac{11}{32}\frac{s}{N_c^2T^3} + \frac{3}{8}\frac{F}{N_c^2T^4} \right)
        \left(1 - 2 \frac{d \log\mathcal{Q}}{d\lambda_h} \bigg/ \frac{d\log r_h}{d\lambda_h} \right)^2
        \left(\frac{d \log r_h}{d \lambda_h}\right)^2\,.
\end{equation}
\begin{figure}
    \centering
    \includegraphics[height=5cm]{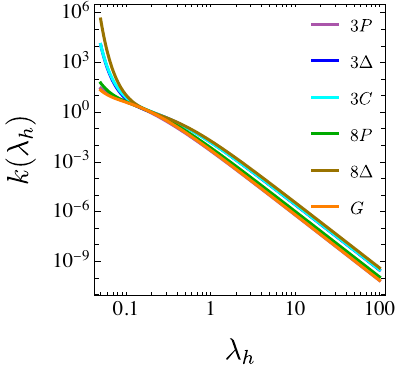}
    \includegraphics[height=5cm]{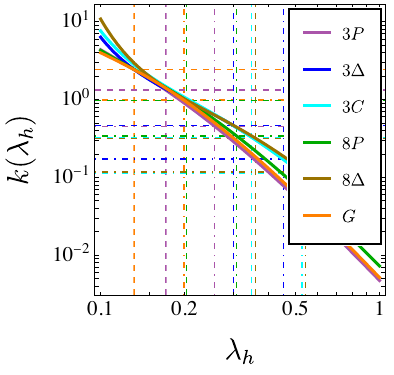}
    \caption{\textit{Left:} coefficient $k$ of the kinetic term, as a function of $\lambda_h$. \textit{Right:} zoom in on the region of interest for the tunnelling process. The vertical grid lines correspond to $\lambda_{h,c}$ and $\lambda_{h,\mathrm{min}}$ for each benchmark. The horizontal grid lines are at the corresponding value of $k$. The plot shows that in the relevant $\lambda_h$ range $k\sim\mathcal{O}(10^{-1}-1)$.}
    \label{fig:kinetic term}
\end{figure}
Figure~\ref{fig:kinetic term} shows the behaviour of $k(\lambda_h)$. 
The appearance of the thermodynamic functions $s,\; F$ in Eq.~\eqref{eq:kin} is just a convenient way of rewriting the temperature-dependent geometric quantities $\mathcal{G},\;C$, which are introduced as the constants controlling the UV asymptotics of $b(r),\lambda(r)$ in Eq.~\eqref{eq:b UV}-\eqref{eq:f UV}.
All quantities are computed at the temperature $T(\lambda_h)$ with $T(\lambda_h) \neq T$: It is $T_h$ that determines the geometry, not $T\,,$ since $T$ only enters through the period.

From the kinetic term coefficient $k(\lambda_h)$ we can obtain a canonically normalized variable $\tilde\lambda_h$ defined as $d\tilde\lambda_h = T_c N_c\sqrt{2k}d\lambda_h$, which will turn out useful to understand certain features of the tunnelling action in Sec.~\ref{sec:Bubblenuc} below.

Because the procedure to obtain Eq.~\eqref{eq:kin} introduces some large uncertainties, we will derive our results both using $k(\lambda_h)$ and using a set of constant values of $k$, which we choose to be
\begin{equation}
    k \in \{10^{-2}, 10^{-1}, 1, 10\}\,.
\end{equation}
This set spans the values assumed by $k(\lambda_h)$ in the range of $\lambda_h$ relevant for tunnelling, around the potential barrier and the value corresponding to the critical temperature $\lambda_{h,c}$. As we will show when discussing the phase transition parameters in Sec.~\ref{sec:PTGWs}, the results obtained with the kinetic term of Eq.~\eqref{eq:kin} can be reproduced by an appropriate choice of the constant value $k$, typically around $10^{-1}$.

\section{Confined-Deconfined Interface Tension}\label{sec:surface tension}

A central quantity in the context of FOPTs in strongly coupled theories is the confined--deconfined interface tension, which determines the free-energy cost of forming an interface and directly enters the thin-wall description of critical bubbles.
In particular, a number of lattice studies have aimed at determining this quantity at $T=T_c$~\cite{Kajantie:1989xk, Lucini:2003zr, Lucini:2005vg, Lucini:2012gg, Rindlisbacher:2025dqw}, where bubble nucleation is blocked as the action diverges, and phases can coexist separated by a domain wall.%
\footnote{An interesting step forward for lattice calculations was achieved in Ref.~\cite{Rummukainen:2026etj}, in which a critical bubble was resolved for the first time on the lattice, for a confined to deconfined transition in $\SU{8}$ Yang-Mills theory. The deconfined to confined transition, which is the most relevant for cosmology, could not yet be resolved on the lattice.}

Extrapolating lattice results to the continuum limit, Ref.~\cite{Rindlisbacher:2025dqw} obtained, for $N_c\geq4$,
\begin{equation}\label{eq:sigma Tc3}
    \frac{\sigma_c}{T_{c}^{3}} = 0.0182(7)N_{c}^{2}-0.194(15)\,,
\end{equation}
where $\sigma_c$ indicate the tension at the critical temperature $T_c$.
Estimates of the confining-deconfining interface tension that do not rely on lattice simulations remain scarce in the literature.\footnote{One attempt at estimating $\sigma$ using a matrix model is found in Ref.~\cite{Pisarski:2012bj}, which finds $\sigma\rightarrow 0\,, N_{c}\rightarrow\infty\,.$} 
Therefore, we want to compare lattice results with those obtained in IHQCD with the leading-gradient effective action introduced in Sec.~\ref{sec:effective action}. The surface tension is defined as the action computed across the interface, for a planar wall configuration. Taking into account the fact that $\lambda_h$ is not canonically normalized, the surface tension is
\begin{equation}\label{eq:FullTension}
    \sigma_c = 2 T_{c}^{3}N_{c}^{2}\int_{\lambda_{h,c}}^{\infty}d\lambda'_h\,\sqrt{ k(\lambda'_h)  \frac{V_\mathrm{eff}(\lambda'_h,T_c)}{T_{c}^{4}N_{c}^{2}}}\,.
\end{equation}
In Tab.~\ref{tab:surface tension}, we summarize the values of $\sigma$ that we obtain for the different benchmark points. The last column shows the ratio of the surface tension computed in IHQCD via Eq.~\eqref{eq:FullTension}, over the lattice one, obtained from the $N_c\to\infty$ limit of Eq.~\eqref{eq:sigma Tc3}, $\sigma/T_c^3\approx0.0182$.
The ratio turns out to be a factor $\lesssim2$ for our benchmarks, which can be considered a pretty remarkable agreement.
Indeed, as discussed in Sec.~\ref{sec:effective action}, we are not able to properly derive the kinetic term $k(\lambda_h)$, and Eq.~\eqref{eq:kin} is constructed as a physically motivated ansatz. A different normalization, or a different functional form of $k(\lambda_h)$ could have led to a very different result. In this sense, we consider this as a non-trivial cross-check of the validity of Eq.~\eqref{eq:kin}.

Some level of discrepancy between our results and the lattice ones is expected, since Eq.~\eqref{eq:sigma Tc3} provides a good fit only for $N_c\geq 4$, but the main source of uncertainty here is the precise determination of the kinetic term.%
\footnote{A recent result using a large-$D$ effective theory applied to IHQCD~\cite{Jarvinen:2026her} finds the confined/deconfined surface tension to be within the same ballpark as lattice.}

For constant $k$, the integral of Eq.~\eqref{eq:FullTension} diverges in the IR $\lambda_h\to\infty$ for our effective potential, which vanishes logarithmically more slowly than $\lambda_h^{-2}$ in the IR. The surface tension cannot be computed in this case, and the thin-wall limit is not well defined.

\begin{table}
    \centering
    \begin{tabular}{cc|c|c|c|c}
        $N_c$ & fit on & $V_1$ & $V_3$ & $\sigma/(N_c^2 T_c^3)$ & $\sigma/\sigma_\mathrm{lat}^{N_c\to\infty}$ \\
        \hline
        & P & 12 & 380 & 0.0243 & 1.33 \\
        3 & $\Delta$ & 5 & 50 & 0.0353 & 1.94 \\
        & combined & $4.5$ & 70 & 0.0267 & 1.47 \\
        \hline
        & P & 9 & 180 & 0.0285 & 1.57 \\
        8 & $\Delta$ & 4 & 40 & 0.0331 & 1.82 \\
        & combined & 4 & 40 & 0.0331 & 1.82 \\
        \hline
        \multicolumn{2}{c|}{G\"ursoy et al.~\cite{Gursoy:2009jd}} & 14 & 170 & 0.0433 & 2.38 \\
    \end{tabular}
    \caption{Confined/deconfined interface tension at the critical temperature for the different fitting benchmark points. The values are compared to the $N_c\to+\infty$ limit of Eq.~\eqref{eq:sigma Tc3}, which was obtained in Ref.~\cite{Rindlisbacher:2025dqw}.
    }
    \label{tab:surface tension}
\end{table}

\section{Bubble Nucleation in $\SU{N_c}$ Confining Gauge Theories}
\label{sec:Bubblenuc}

In this section, we will study thermal bubble nucleation throughout the metastable deconfined branch using the effective action derived in Sec.~\ref{sec:effective action}.
We restrict the analysis to static, $\mathrm O(3)$-symmetric bounces, which are expected to dominate finite-temperature tunnelling in the limited-supercooling regime considered here.

The central object one calculates is the nucleation rate of critical bubbles.
Below we will discuss its derivation and elaborate on its dependence on the number of colours, on the choice of the kinetic term $k$, and on the values of $\{V_1,V_3\}$.

The calculation of the bubble nucleation rate relies on the standard bounce action procedure. The equation of motion for $\lambda_h$ needs to be modified with respect to the standard one to take into account the non-canonical kinetic term $k(\lambda_h)$. 
Alternatively, one could use the canonically normalized variable $\tilde\lambda_h$ and solve its equation of motion, but we found this procedure numerically more demanding, since it requires an extra interpolation. Instead, we will use $\tilde\lambda_h$ to understand the comparison with the thin-wall results below.

Assuming an $\mathrm{O}(3)$-symmetric bubble with $\rho=(\vec x^2)^{1/2}$, and taking into account the non-canonical kinetic term, the equation of motion for $\lambda_h(\rho)$ is
\begin{equation}\label{eq:bounce eom}
    \frac{d^{2}\lambda_{h}}{d\rho^{2}} + \frac{2}{\rho}\frac{d\lambda_{h}}{d\rho} + \frac{1}{2 k}\frac{d k}{d\lambda_{h}}\left(\frac{d\lambda_{h}}{d\rho}\right)^{2} = \frac{1}{2N_c^2 T_c^2 \,k}\frac{\partial V_\mathrm{eff}}{\partial\lambda_{h}} \,,
\end{equation}
with boundary conditions
\begin{equation}\label{eq:bounce bc}
    \left\{
        \begin{array}{l}
            \lambda_h(\rho\to\infty) = \lambda_h^\mathrm{BBH}\,, \\
            \displaystyle \frac{d\lambda_h}{d\rho} (0) = 0\,. 
        \end{array}
    \right.
\end{equation}
For the numerical evaluation, the equation of motion is most conveniently rewritten defining
\begin{equation}
    y \equiv T_c\,\rho \,,\qquad \tau\equiv \frac{T}{T_c} \,,\qquad \widetilde V_\mathrm{eff} \equiv \frac{V_\mathrm{eff}(\lambda_{h},T)}{N_c^2 T_c^4} \,,\qquad p(y) \equiv \sqrt{2k(\lambda_h)}\,\frac{d\lambda_h}{dy} \,,
\end{equation}
getting rid of the explicit $N_c,T_c$ dependence, and then solved with a shooting procedure. We discuss more details in App.~\ref{sec:bounce}. 
All our findings have been cross-checked with the publicly available code VacuumTunneling~\cite{Hua:2025fap}, which allows one to modify the kinetic term easily.

From the solution of Eqs.~\eqref{eq:bounce eom},~\eqref{eq:bounce bc} the bounce action can be easily computed.
If the kinetic term is a function of $\lambda_h$, using rescaled variables its value is
\begin{align}
    \mathcal S_B & = N_c^2 \frac{4\pi}{\tau} \int dy \, y^2  \, \left[ k(\lambda_h(y)) \,  \left(\frac{d\lambda_h(y)}{dy}\right)^2 + \widetilde V_\mathrm{eff} (\lambda_h(y), \tau)
    - \widetilde V_\mathrm{eff} (\lambda_h^\mathrm{BBH}, \tau) \right] \\
    & = -2 N_c^2 \frac{4\pi}{\tau} \int dy \, y^2  \, \left[\widetilde V_\mathrm{eff} (\lambda_h(y), \tau)
    - \widetilde V_\mathrm{eff} (\lambda_h^\mathrm{BBH}, \tau) \right]\,,
\end{align}
where the second line was obtained using the equation of motion.
A further simplification arises if $k=\text{const}$, in which case it is convenient to rescale
\begin{equation}
    y\equiv \frac{T_c}{\sqrt{2k}}\rho \,.
\end{equation}
The equation of motion becomes independent of $k$ and the action reads
\begin{equation}
    \mathcal S_B = N_c^2 \, (2k)^{3/2} \, \frac{4\pi}{\tau} \int dy \, y^2  \, \left[\left( \frac{1}{2} \left(\frac{d\lambda_h}{dy}\right)^2 + \widetilde V_\mathrm{eff} (\lambda_h, \tau) \right)
    - \widetilde V_\mathrm{eff} (\lambda_h^\mathrm{BBH}, \tau) \right] \,,
\end{equation}
where, this time, we could extract a $k^{3/2}$ scaling.

\begin{figure}
    \centering
    \includegraphics[width=0.32\linewidth]{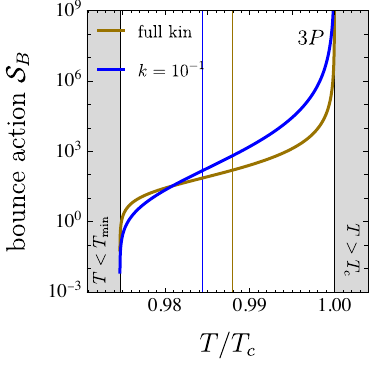}
    \includegraphics[width=0.32\linewidth]{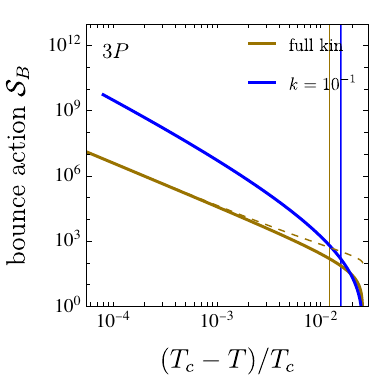}
    \includegraphics[width=0.32\linewidth]{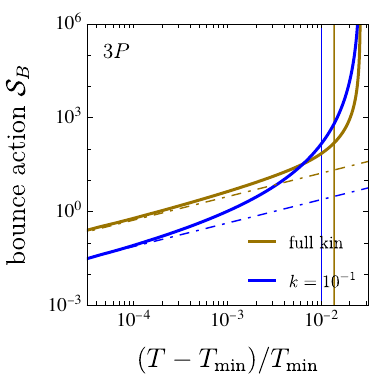}
    \caption{
    \textit{Left:} Bounce action computed numerically solving Eq.~\eqref{eq:bounce eom}, for $k = 10^{-1}$ and for $k$ as in Eq.~\eqref{eq:kin}, for the 3P benchmark, and $N_c=3$. The vertical lines correspond to the nucleation temperature in the two cases.
    \textit{Center:} Zoom in on the region $T\simeq T_c$, comparing the numerical result (solid) with the thin-wall limit in (dashed).  The thin-wall result is only defined for the $\lambda_h$-dependent $k(\lambda_h)$, see text.
    \textit{Right:} Result for $T\to T_\mathrm{min}$. For the ansatz in Eq.~\eqref{eq:kin}, the numerical result (solid) scales as $\sim (T-T_\mathrm{min})^{3/4}$ (dot-dashed). This behaviour is barely visible for constant $k$.}
    \label{fig:S3T}
\end{figure}

We show in Fig.~\ref{fig:S3T} the behaviour of the bounce action $\mathcal{S}_{B}$ with the temperature. In particular, the overall behaviour is displayed in the left panel, comparing the full kinetic term $k(\lambda_h)$ with a constant value.

The radius of the nucleated bubble is controlled by the only dimensionful quantity of the problem, $T_c$ (or equivalently, $\Lambda$). We find that, at nucleation, the bubble radius $R_n$ is of order $T_c^{-1}$ or larger and grows with $k$, with a dependence on the value of $V_1,V_3$ and $N_c$. This is relevant for the results of Ref.~\cite{Missoni:2026mvx}: in the presence of a non-zero $\theta$ angle, the probability of nucleating bubbles in different vacuum branches is exponentially suppressed when $R_n/T_c^{-1} \gtrsim1$, unless $\theta$ is tuned to be close to $\pi$. We refer to Ref.~\cite{Missoni:2026mvx} for further details.

\begin{figure}
    \centering
    \includegraphics[width=0.32\linewidth]{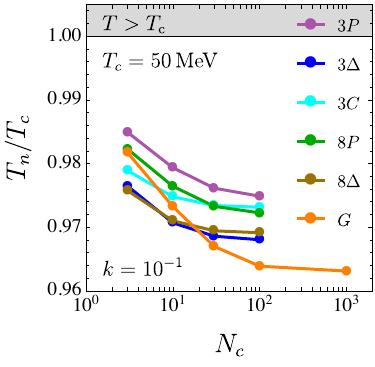}
    \includegraphics[width=0.32\linewidth]{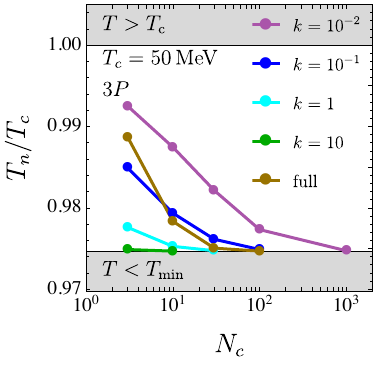}
    \includegraphics[width=0.32\linewidth]{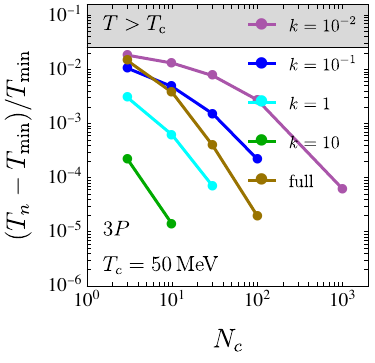}
    \caption{Scaling of the nucleation temperature with the number of colours. \textit{Left:} we fix $k=10^{-1}$ and see the effect of varying the parameters $V_1,V_3$. \textit{Center:} for the 3P benchmark point, we let $k$ vary. \textit{Right:} Again letting $k$ vary, zooming in on the region close to $T_\mathrm{min}$. In all plots $T_c = 50\,\mathrm{MeV}$, although this value has a negligible effect on the ratio $T_n/T_c$.}
    \label{fig:Tnucl}
\end{figure}

\medskip

The thermal nucleation rate per unit time and unit volume $\Gamma(T)$ can be computed from $\mathcal S_B$ as
\begin{equation}
    \frac{\Gamma(T)}{T_c^4} = \left(\frac{\mathcal S_{B}}{2\pi}\right)^{3/2} \tau^{4} \, e^{-\mathcal S_{B}} \,.
\end{equation}

We identify the nucleation temperature $T_n$ as the one at which
\begin{equation}
    \frac{\Gamma(T_n)}{H(T_n)^{4}} = 1 \,,
\end{equation}
where $H$ is the Hubble rate. 
In Sec.~\ref{sec:PTGWs}, when computing the phase transition parameters, we will always refer to the nucleation temperature. Although, in principle, a distinction should be made between the temperature of nucleation and that of percolation $T_p$, here the two temperatures are always very close to each other due to the small amount of possible supercooling. Moreover, we were not interested in achieving high precision in the calculation of the PT parameters. Hence, we assumed for simplicity $T_p\simeq T_n$.

Figure~\ref{fig:Tnucl} displays the dependence of $T_n$ on $N_c$ and on the other free parameters. The right panel shows how increasing the kinetic term $k$ lowers the nucleation temperature $T_n$.

\medskip

Before closing this section, we would like to comment on the validity of the thin-wall approximation for the bounce calculation. For the theory to be in the thin-wall regime, a necessary condition is that the true and the false vacuum are almost degenerate, their difference being much smaller than the height of the potential barrier between them. Since the degeneracy is exact at $T=T_c$, and the amount of supercooling is forced to be small, it may seem self-consistent to assume the thin-wall limit, as it is often done in the literature. The presence of a minimal temperature introduces a caveat in this logic. As the temperature lowers towards $T_\mathrm{min}$, the energy difference of the two minima gets closer to the height of the potential barrier, until the two coincide at $T_\mathrm{min}$. As a consequence, the thin-wall approximation is valid only very close to $T_c$, when the energy difference is small. This behaviour is clear from the center panel of Fig.~\ref{fig:S3T}. The solid and dashed lines, representing the full numerical result and the thin-wall approximation, respectively, get closer to each other only for $T\to T_c$. 

For constant $k$, we expect the thin-wall approximation to fail, based on the canonically normalized order parameter $\tilde\lambda_h$, illustrated in the right panel of Fig.~\ref{fig:Veff}. For the ansatz $k(\tilde\lambda_h)$, the field separation between the two minima is finite, and the thin-wall approximation is applicable close to $T_c$, contrarily to the constant $k$ case in which the minima are infinitely far.
More formally, for our choice of the potential and constant $k$ the thin-wall limit cannot even be properly defined, due to the diverging surface tension $\sigma$ (see Sec.~\ref{sec:surface tension}).

We finally evaluate the scaling of the bounce in the opposite regime $T\to T_\mathrm{min}$, and show it in the right panel of Fig.~\ref{fig:S3T}. For $k(\lambda_h)$ as in Eq.~\eqref{eq:kin}, we find a behaviour compatible with $\mathcal S_B\sim (T-T_\mathrm{min})^{3/4}$ as suggested in Ref.~\cite{Hoyos:2026eoq}, while for constant $k$ the asymptotic behaviour is barely visible at $T\to T_\mathrm{min}$ with our resolution.
This is different from the expectation of Ref.~\cite{Enqvist:1991xw}, that obtain $\mathcal S_{B}\sim (T-T_{\rm min})^{3/2}\,,$ which was anyway obtained with a different form of the potential in the strong supercooling limit. 
The vertical lines in the plot indicate the nucleation temperature: we see that this is always far from the regime of scaling, and the numerical results are always necessary.

\section{Phase Transition Parameters \& Gravitational Waves}\label{sec:PTGWs}

In this section we compute the PT parameters and the corresponding GW spectra. We will assume that GWs are produced only from sound waves in the plasma, and adopt the template provided by the LISA Cosmology Working Group~\cite{Caprini:2019egz}.

We will start by discussing the relevant parameters derived from the underlying particle physics model, i.e. the strength of the phase transition $\alpha$ and the inverse duration of the phase transition $\beta/H$. We will then turn our attention to the wall velocity. Finally, we will compute the peak amplitude and frequency of the GW signal.

\subsection{Phase Transition Strength $\alpha_{n}$}

\begin{figure}
    \centering
    \includegraphics[width=0.3\linewidth]{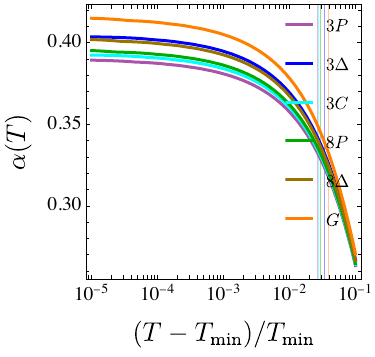}
    \includegraphics[width=0.3\linewidth]{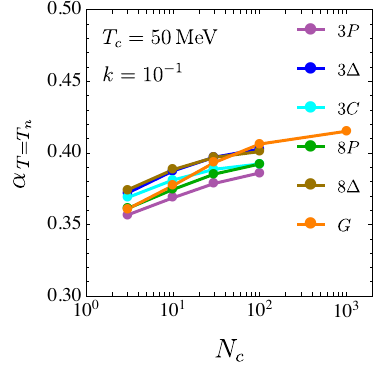}
    \includegraphics[width=0.3\linewidth]{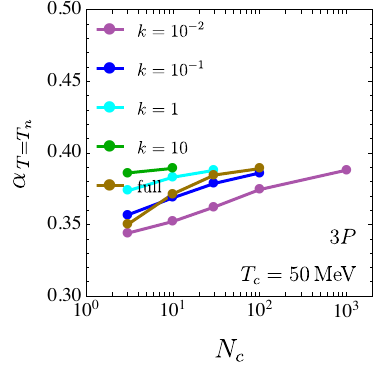}
    \caption{Energy fraction $\alpha$ released in the phase transition. \textit{Left:} $\alpha$ as a function of temperature close to $T_\mathrm{min}$, varying the potential parameters $V_1,V_3$. The vertical lines highlight the critical temperature. \textit{Center and Right:} $\alpha$ at nucleation, varying $N_c$. For larger $N_c$ nucleation takes place closer to $T_\mathrm{min}$, with $\alpha$ going to a finite value $\sim 0.40$. In all plots $T_c = 50\,\mathrm{MeV}$, although this value has a negligible effect on $\alpha$.}
    \label{fig:alpha}
\end{figure}

The PT strength is quantified by $\alpha$, defined as the change in the trace anomaly divided by the enthalpy evaluated at the nucleation temperature (or at percolation):
\begin{equation}
    \alpha\big|_{T=T_{n}} =\frac{1}{3} \frac{\Delta}{w}\,.
\end{equation}
This parameter captures the available energy that can be converted into fluid motion. In the large $N_c$ limit, we are implicitly assuming that the thermodynamic contribution of the confined phase is negligible, such that $\alpha$ is determined solely by the thermodynamic quantities of the deconfined phase.
Figure~\ref{fig:alpha} shows the values of $\alpha$ that we obtain in our setup and its dependence on $N_c$, $k$ and $V_1,V_3$. At $T_\mathrm{min}$, $\alpha$ tends to a finite value $\alpha\approx0.39-0.40$, with a small dependence on the potential parameters. This is the value that we observe at nucleation for large $N_c$, as $T_n\to T_\mathrm{min}$. The result is compatible with the value obtained in Ref.~\cite{Huber:2025qbl}, $\alpha_{N\gg1}\simeq 0.39$.

\subsection{Inverse Duration of The Phase Transition $\beta/H_n$}

\begin{figure}
    \centering
    \includegraphics[width=0.3\linewidth]{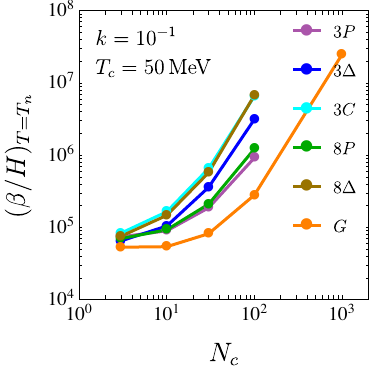}
    \includegraphics[width=0.3\linewidth]{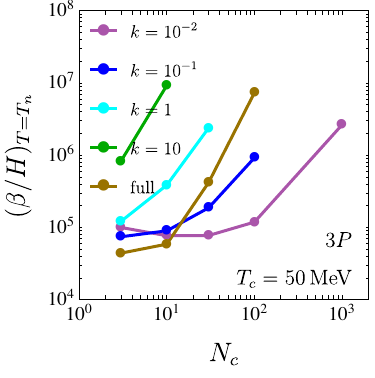}
    \caption{
    Inverse duration of the phase transition $\beta/H$, computed at the nucleation temperature, as a function of the number of colours. The plot shows the result of two competing effects: as $N_c$ grows, the nucleation temperature decreases, and so does $\beta$. On the other hand, the action itself is proportional to $N_c^2$.}
    \label{fig:beta/H}
\end{figure}

Next, we consider the inverse PT duration, denoted with $\beta$ (not to be confused with the inverse temperature defined above), which is compared against the Hubble rate $H(T)$. The dimensionless quantity $\beta/H$ together with the bubble wall velocity directly controls the average bubble separation radius.
For a fast PT, one can approximate the false vacuum decay rate as $\Gamma \simeq e^{\beta(t-t_{n})}$, and obtain $\beta/H$ as
\begin{equation}\label{eq:beta}
    \frac{\beta}{H} = T\left( \frac{d\mathcal S_B}{dT}\right)\bigg|_{T = T_{n}} = T\frac{d}{dT}\left( \frac{\mathcal{S}_{3}}{T} \right)\bigg|_{T = T_{n}}\,.
\end{equation}
The effect of a large $\beta$ is to decrease the average separation between the nucleated bubbles and hence, as we will see below, to increase the peak frequency of the gravitational-wave signal and to decrease its amplitude.
Figure~\ref{fig:beta/H} shows the prediction of $\beta/H$ within our setup and its dependence on  $N_c$, $k$, and the parameters $V_1,V_3$. We obtain very large values of $\beta$ throughout the relevant parameter space, corresponding to a very rapid phase transition. This, as we will discuss below, severely suppresses the amplitude of the GW signal and shifts it to the high-frequency range.

\subsection{Bubble Wall Velocity $v_{w}$}\label{sec:wall velocity}

The most challenging parameter to compute accurately is the bubble wall velocity $v_w$, which generically depends on the out-of-equilibrium dynamics of the plasma and has received great attention in recent years. Even for weakly coupled theories, where a perturbative treatment is possible, the calculation remains challenging~\cite{Bodeker:2009qy, Megevand:2009gh,  Konstandin:2014zta, Bodeker:2017cim,  Hoche:2020ysm, Azatov:2020ufh, Wang:2020zlf, Dorsch:2021ubz, Gouttenoire:2021kjv, DeCurtis:2023hil, DeCurtis:2024hvh, Branchina:2025adj, Branchina:2026nql, Krajewski:2024xuz, Krajewski:2024zxg, Krajewski:2026kcm, Dorsch:2026lmo}, although it can now be tackled with publicly available codes~\cite{Ekstedt:2024fyq, vandeVis:2025plm}.
At strong coupling the problem is even more involved, and holography has been used as a tool to address it~\cite{Baldes:2020kam, Bigazzi:2021ucw, Bea:2021zsu, Bea:2022mfb, Janik:2022wsx}.

\begin{figure}
    \centering
    \includegraphics[width=0.3\linewidth]{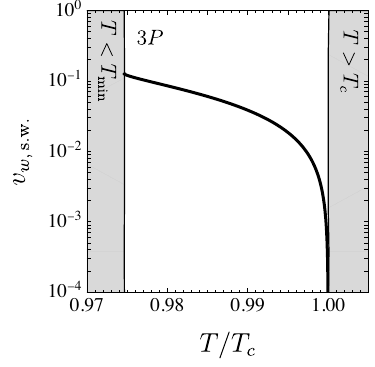}
    \includegraphics[width=0.3\linewidth]{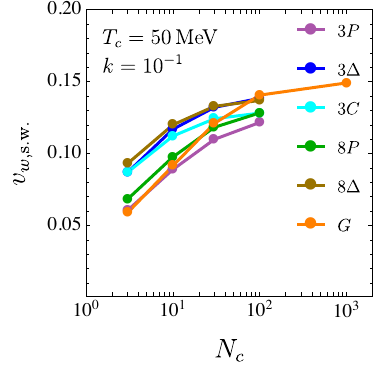}
    \includegraphics[width=0.3\linewidth]{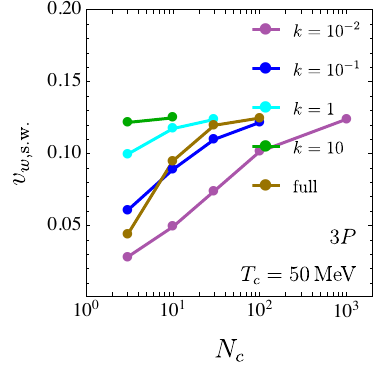}
    \caption{Wall velocity $v_w$ in the simple-wave approximation of Ref.~\cite{Janik:2022wsx}. \textit{Left:} $v_w$ as a function of $T$. \textit{Center} and \textit{right:} $v_w$ computed at the nucleation temperature as a function of $N_c$, varying the kinetic term coefficient and the parameters $V_1,V_3$.}
    \label{fig:wall velocity}
\end{figure}

Alongside these first-principles computations, several hydrodynamic estimates have been proposed that bypass the microscopic friction calculation altogether: the local thermal equilibrium approach of Refs.~\cite{Ai:2021kak, Ai:2023see}, the simple-wave picture of Ref.~\cite{Janik:2022wsx}, valid for planar walls, the large-enthalpy-jump limit of Ref.~\cite{Sanchez-Garitaonandia:2023zqz}, which extends the latter to spherical bubbles, and the more recent hydrodynamic study of Ref.~\cite{Mateos:2026moc}. In this work we adopt the simple-wave formula~\cite{Janik:2022wsx},
\begin{equation}
v_{w,\,\mathrm{s.w.}} = \tanh\left(\int_{T_n}^{T_c} \frac{dT}{T \, c_s(T)}\right),
\end{equation}
which has the advantage of being closed-form, whereas the spherical extension requires a numerical solution of the hydrodynamic equations ahead of the wall. The two agree at small supercooling for planar walls, but for spherical bubbles the simple wave is expected to underestimate $v_w$ by a factor of order unity in our regime~\cite{Sanchez-Garitaonandia:2023zqz}.
We show the behaviour of the simple-wave velocity in Fig.~\ref{fig:wall velocity}. We notice that $v_{w,\,\mathrm{s.w.}}$ grows when the nucleation temperature decreases, and it is cut at $T_\mathrm{min}$, which is why all curves stop around the same value in the center and right panels of Fig.~\ref{fig:wall velocity}.
To gauge the sensitivity of the gravitational-wave signal to this choice, we also present results for the benchmark values $v_w = 1$, $0.1$ and $0.01$ and compare them with the simple-wave prediction.

\subsection{Gravitational Waves From Sound Waves}

There are three sources of gravitational waves at the confinement phase transition: the scalar field gradient energy stored in the bubble wall, sound waves and turbulence.

The dark plasma in our scenario thermalizes and its gluon states combine into massive glueballs inside the bubble, acting on the expanding wall as a strong friction term. The wall, as discussed in Sec.~\ref{sec:wall velocity}, reaches a terminal velocity, and expands as a deflagration.
For a non-runaway bubble, the energy stored in the bubble wall scales as $\sim\sigma \, \gamma_v \,R^2$, with $\gamma_v$ the constant relativistic factor and $R$ the radius of the bubble. The energy in the heated plasma in front of the bubble scales instead as the area times the thickness of the shell, which is itself proportional to $R$. Hence, the energy in the plasma grows as the bubble volume, and soon dominates over the bubble wall contribution, and the latent heat is converted into fluid motion, with both a compressional (sound waves) and a turbulent part. For the purpose of this work, we focus on the sound-wave contribution, which is the dominant source for our range of PT parameters~\cite{Caprini:2019egz,Caprini:2024hue}.

We estimate the GW signal using the template of the LISA Cosmology Working Group~\cite{Caprini:2019egz}, keeping only the peak amplitude and frequency, neglecting the spectral shape of the signal.
We assume that the dark sector shares the temperature of the visible one.
The kinetic energy fraction $K$ entering the GW amplitude is the bulk kinetic energy of the fluid involved in the transition, normalized to the total energy density of the universe. Consistently with the assumption that the dark sector and the visible one have the same temperature, as already discussed in Sec.~\ref{sec:YMCosmo}, we compute $K$ as
\begin{equation}\label{eq:K}
    K = \frac{\kappa\,\alpha}{1+\alpha}\,.
\end{equation}
The efficiency factor $\kappa(\alpha,v_w)$ is taken from the hydrodynamic analysis of Ref.~\cite{Espinosa:2010hh}. Here $\alpha$ and $\kappa$ are determined by the dark fluid alone, and do not depend on whether this is in thermal equilibrium with the SM plasma.
If the two sectors had been thermally decoupled, but still living at the same $T$, the RHS of Eq.~\eqref{eq:K} would have been multiplied by the fraction $r_d$ of the radiation energy density carried by the dark plasma~\cite{Breitbach:2018ddu,Fairbairn:2019xog,Finetti:2026ool},
\begin{equation}\label{eq:darkfraction}
    r_d = \frac{2(N_c^2-1)}{g_{*\rm SM}+2(N_c^2-1)} \,,
\end{equation}
which ranges from $r_d\gtrsim 0.1$ for $N_c=3$ at $T\gtrsim100\,\mathrm{GeV}$ to $r_d\approx1$ for $N_c\gtrsim10$. In any case, this distinction would only be a minor correction to our results, and we adopt Eq.~\eqref{eq:K} in the following.
The other relevant parameters for the GW spectrum are the Hubble rate $H_*$, the total number of relativistic degrees of freedom $g_*$ and the mean bubble separation at
percolation $R_* = (8\pi)^{1/3}\max(v_w,c_s)/\beta$, where a star denotes quantities evaluated at the time of percolation.

\begin{figure}
    \centering
    \includegraphics[width=0.3\linewidth]{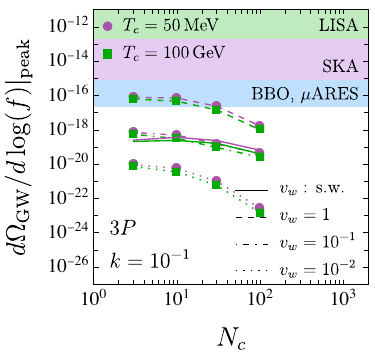}
    \includegraphics[width=0.3\linewidth]{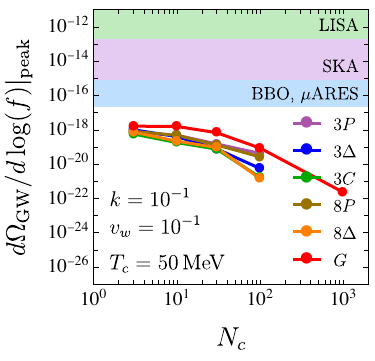}
    \includegraphics[width=0.3\linewidth]{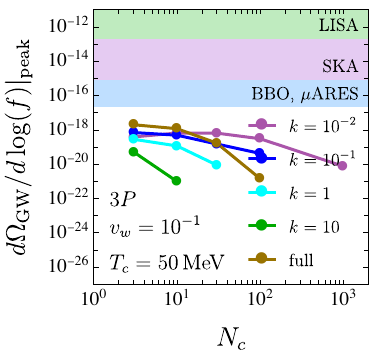}
    \caption{Peak amplitude of the GW spectrum as a function of $N_c$ for LISA~\cite{LISACosmologyWorkingGroup:2022jok}, SKA~\cite{Schmitz:2020syl} and BBO~\cite{Schmitz:2020syl}/$\mu$ARES~\cite{Sesana:2019vho}. \textit{Left:} we vary the critical temperature (with a tiny effect) and the wall velocity. We compare the result using the simple-wave approximation with three constant values. \textit{Center:} We vary $V_1,V_3$. \textit{Right:} Dependence on the kinetic term coefficient.}
    \label{fig:GW peak}
\end{figure}

\begin{figure}
    \centering
    \includegraphics[width=0.3\linewidth]{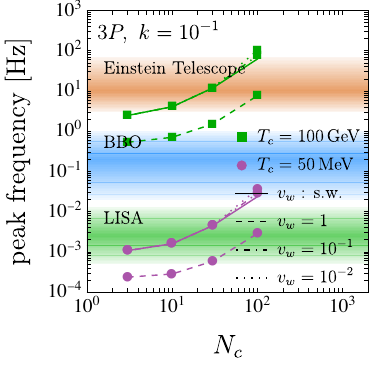}
    \includegraphics[width=0.3\linewidth]{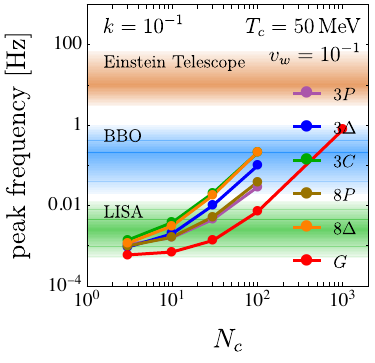}
    \includegraphics[width=0.3\linewidth]{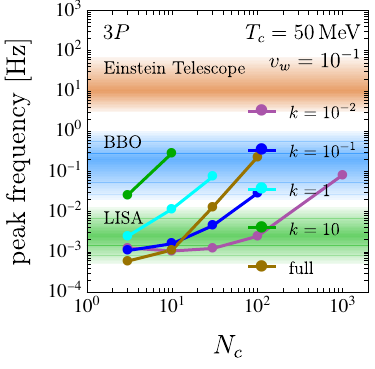}
    \caption{Peak frequency of the GW spectrum for LISA~\cite{LISACosmologyWorkingGroup:2022jok}, BBO~\cite{Schmitz:2020syl} and Einstein Telescope~\cite{ET:2025xjr}. \textit{Left:} we show the effect of the wall velocity and of the choice of $T_c$. \textit{Center:} dependence on the choice of $V_1$, $V_3$, for fixed $k$, $v_w$ and $T_c$. \textit{Right:} effect of $k$, for fixed $V_1$, $V_3$, $v_w$ and $T_c$.}
    \label{fig:GW frequency}
\end{figure}

In our model the shock formation time $\tau_{\rm sh}\simeq R_*/K^{1/2}$ is shorter than a Hubble time,
so the sound-wave source is short-lived and the peak amplitude reads
\begin{equation}\label{eq:GWpeak}
    h^2\Omega_{\rm GW}(f_p) \simeq 0.687\, F_{\rm gw,0}\, \tilde\Omega_{\rm gw}\,
    \frac{K^{3/2}\,(H_*R_*)^2}{c_s},
    \qquad
    F_{\rm gw,0} = 3.57\times10^{-5}\left(\frac{100}{g_*}\right)^{1/3},
\end{equation}
with $\tilde\Omega_{\rm gw}\simeq 10^{-2}$ from simulations, while the peak frequency today is
\begin{equation}\label{eq:GWfreq}
    f_p \simeq 26\,\mu{\rm Hz}\,\frac{1}{H_*R_*}\left(\frac{T_n}{100\,{\rm GeV}}\right)
    \left(\frac{g_*}{100}\right)^{1/6}.
\end{equation}
To be precise, the peak frequency should be computed at the reheating temperature after the transition, which is however only a few percent above $T_n$. The percolation temperature is also very well approximated by $T_n$ in our setup. We thus chose to approximate both with $T_n$ for simplicity.
Eq.~\eqref{eq:GWpeak} includes the suppression factor $H_*\tau_{\rm sh}$ relative to the long-lasting case. Figures~\ref{fig:GW peak} and~\ref{fig:GW frequency} show the resulting peak amplitude and frequency as a function of $N_c$ for the wall velocities discussed in Sec.~\ref{sec:wall velocity}, and for different choices of the model parameters.
The main effect in the $N_c$ dependence of the amplitude is  
the rapid growth of $\beta/H_*$ as $T_n$ approaches the end of metastability, which enters as $(H_*/\beta)^2$ which is the dominant effect. The maximal amplitude we find is $h^2\Omega_{\rm GW}(f_p)\simeq 10^{-16}$, reached for $N_c \lesssim 10$ and $v_w = 1$.

\section{Discussion \& Conclusions}\label{sec:Conclusion}

In this work, we study the first-order confinement phase transition in $\mathrm{SU}(N_c)$ Yang-Mills theory within the Improved Holographic QCD framework, and the gravitational waves signal that would be generated if such a PT takes place in a dark sector in the early universe.

In Sec.~\ref{sec:QGPLat} we perform a scan of the model free parameters to fit the thermodynamics to lattice data. The model can reproduce the data pretty well, although not at the level of precision of the lattice calculation. We identified 6 different benchmark models, depending on whether the fit was done on pressure, on the trace of the energy-momentum tensor, or combining the two, and on whether $N_c=3$ or $N_c=8$ data were analysed. This, together with the use of more recent lattice data, updates the results of Ref.~\cite{Gursoy:2009jd}.

Section~\ref{sec:max supercooling} discusses the amount of supercooling that the model allows. When the theory is fitted against $\mathrm{SU}(N_c)$ lattice data, we found that this cannot exceed $(T_c-T_\mathrm{min})/T_c \sim 3\% $. If instead the parameters are left free to vary, supercooling is bounded from above at a maximum of about $(T_c-T_\mathrm{min})/T_c \lesssim 60\% $. The existence of a maximum supercooling is consistent with the backreaction of the dilaton field on the metric, as discussed in recent literature~\cite{Mishra:2024ehr, Ismail:2026tyb}.

The confinement phase transition is described, in the gravitational theory, by the value of the dilaton field at the horizon, $\lambda_h$, that acts as an order parameter. In Sec.~\ref{sec:effective action}, we write down the effective action for $\lambda_h$ at leading order in the gradient expansion, and use it for the calculation of the tunnelling rate.
An important intermediate step is the construction of the kinetic term, which could not be rigorously derived from first principle. As a non trivial cross-check, we compute the wall tension in the thin-wall limit and show that this reproduces the lattice results to $\mathcal{O}(1)$ accuracy.
The thin-wall approximation is valid only very close to the critical temperature $T_c$. As we discuss in Sec.~\ref{sec:Bubblenuc}, the existence of a minimal temperature invalidates this approximation in most of the parameter space, and a shooting algorithm is needed to compute the bounce.

After the completion of the PT, the plasma produces gravitational waves via acoustic oscillations. As shown in Sec.~\ref{sec:PTGWs}, we expect the signal to be too small to be detectable in the near future, reaching $\Omega_\mathrm{GW}(f_p)\simeq 10^{-18}$ at the peak frequency and for a realistic calculation of the wall velocity, which raises up to $10^{-16}$ only for runaway bubbles with wall velocity $1$.
The reason for such a small signal is that the PT is very rapid, with its inverse duration $\beta/H$ ranging from $10^5$ to $10^7$ for $N_c$ up to $100$.

Our work motivate several directions for future work.
A more rigorous derivation of the effective action, a better understanding of the strong supercooling regime and a description of the cosmological aspects of the PT are aspects that deserve attention, and which we plan to study in the future.

\section*{Acknowledgements}
We thank Mark Hindmarsh, Manuel Reichert, Jorinde van de Vis, Daniel Schmitt, Philipp Schicho, Maciej Kierkla, Yann Gouttenoire, Mikel Sanchez-Garitaonandia, David Mateos, Wilke van der Schee, John March-Russell, Vazha Loladze, Rashmish Mishra, Bruno Missoni, and Michele Redi for interesting discussions about holography and phase transitions. We also thank James Renwick Hudspith for the valuable discussion on $SU(N_c)$ lattice thermodynamics. NR thanks Alvaro Pastor Gutierrez for enlightening discussions on surface tension calculations with FRG.  
Work in Mainz is supported by the Deutsche Forschungsgemeinschaft (DFG), Project No. 438947057, and by the Cluster of Excellence ``Precision Physics, Fundamental Interactions, and Structure of Matter'' (PRISMA+ EXC 2118/1) funded by the German Research Foundation (DFG) within the German Excellence Strategy (Project No. 39083149). NR acknowledges support in part by the European Union - NextGenerationEU through the PRIN Project ``Charting unexplored avenues in Dark Matter'' (20224JR28W), INFN TAsP and the workshops "Fun with the phases of the universe", "Windows into new Physics in the Sky", and "Numerical simulation of Early Universe Gravitational Waves" for great discussion.

%%%%%%%%%%%%%%%%%%%%%%%%%%%%%%%%%%%%%%%%%%%%%%%%%%%%%%%%%%%%%%%%%%%%%%%%%%%%%%%%%%%%%%%%%
%%%%%%%%%%%%%%%%%%%%%%%%%%%%%%%%%%%%%%%%%%%%%%%%%%%%%%%%%%%%%%%%%%%%%%%%%%%%%%%%%%%%%%%%%
%%%%%%%%%%%%%%%%%%%%%%%%%%%%%%%%%%%%%%%%%%%%%%%%%%%%%%%%%%%%%%%%%%%%%%%%%%%%%%%%%%%%%%%%%
%%%%%%%%%%%%%%%%%%%%%%%%%%%%%%%%%%%%%%%%%%%%%%%%%%%%%%%%%%%%%%%%%%%%%%%%%%%%%%%%%%%%%%%%%%%%%%%%%%%%%%%%%%%%%%%%%%%%%%%%%%%%%%%%%%%%%%%%%%%%%%%%%%%%%%%%%%%%%%%%%%%%%%%%%%%%%%%%%%

\appendix

\section{Improved holographic QCD}
\label{sec:IHQCD detailed}

The goal of this section is to review the results of improved holographic QCD needed to compute the effective action and the phase-transition parameters. We do not attempt a general discussion, nor do we prove any result, referring to the original papers~\cite{Gursoy:2007cb, Gursoy:2007er, Gursoy:2008za, Gursoy:2009jd} for details.
We will also comment on the numerical strategy that we adopted in the paper, which is sometimes a quite tricky matter.

\medskip

Improved Holographic QCD is a five-dimensional holographic model, constructed in such a way that the gravitational theory reproduces the general properties of the QCD-like theory: confinement, the glueball (and possibly meson) spectrum, the finite-temperature phase diagram, and other thermodynamic potentials.
In this section, we aim at reviewing the essential features of the model and the main equations we need for our work, and point the reader to the original literature for the details~\cite{Gursoy:2007cb, Gursoy:2007er, Gursoy:2008za, Gursoy:2009jd}.

The starting point is the action
\begin{equation}
    S=-M_{Pl}^3N_c^2\int_{\mathcal{M}} d^5x \sqrt{g}\left[R-\frac{4}{3}(\partial\Phi)^2 + V(\Phi)\right] + 2M_{Pl}^3N_c^2\int_{\partial\mathcal{M}}d^4x \sqrt{h}\mathcal{K}
\end{equation}
where $\Phi$ is the dilaton field. The last piece is the Gibbons-Hawking-York boundary term, $\mathcal{K}$ being the extrinsic curvature
\begin{equation}
    K_{ab}=\nabla_{\mu}n_\nu=\frac{1}{2}n^\rho\partial_\rho h_{\mu\nu}\quad \mathcal{K}=h^{ab}K_{ab}.
\end{equation}
The effective 5D Newton constant is $G_5=1/(16\pi M_\mathrm{Pl}^3N_c^2)$. It is useful to replace the dilaton $\Phi$ with its exponential $\lambda \equiv \exp\Phi > 0$, which can be identified with the running 't Hooft coupling $\lambda_t = N_c\,g_\mathrm{YM}^2$ in the UV up to a multiplicative factor, $\lambda = \kappa\lambda_t\,,$ which does not affect the physics thanks to an invariance under field rescaling~\cite{Gursoy:2009jd}.
The fifth-dimensional coordinate $r$ corresponds to the RG scale of the 4D theory. The energy scale is identified with the scale factor $b(r)$ in the metric, so that the $\beta$ function for $\lambda$ is
\begin{equation}\label{eq:beta function}
    \beta = \frac{d\lambda}{d\log E} = \frac{d\lambda}{d\log b(r)} \,.
\end{equation}

The phenomenological properties of the model are all encoded in the potential $V(\lambda)$~\cite{Gursoy:2008za}. First of all, $V$ should have a power-law expansion and go to a constant in the UV at $\lambda\to0$, to have an asymptotically AdS geometry:
\begin{equation}
    V(\lambda) = \frac{12}{\ell^2}(1+v_0\lambda+ v_1\lambda^2+\dots)
\end{equation}
Here $\ell$ is the AdS length, which fixes the units of energy and does not enter dimensionless physical quantities like the ratios $F/T^4$ in which we will be interested in this paper.
The first coefficients of the expansion can be obtained by requiring that the first two coefficients of the $\beta$-function in Eq.~(\ref{eq:beta function}) match those of the YM 't Hooft coupling, which is obtained for
\begin{equation}
    \beta_0 = \frac{9}{8}v_0 \quad\text{and} \quad \beta_1 = \frac{9}{4}v_1 -\frac{207}{256} v_0^2 \,.
\end{equation}

The IR $\lambda\to\infty$ properties of the potential are imposed by requiring confinement (an area law for the Wilson loop) and that the theory has a screened singularity, i.e. one that does not require adding new boundary conditions at infinity. This is achieved if the potential grows as
\begin{equation}
    V(\lambda)\sim\lambda^{4/3} (\log\lambda)^{\frac{\alpha-1}{\alpha}}
\end{equation}
with $\alpha\geq 1$~\cite{Gursoy:2007er, Gursoy:2008za}.
The glueball spectrum can be computed as the spectrum of normalizable fluctuations around a solution, and scales as
\begin{equation}
    m_n\sim n^{(\alpha-1)/\alpha} \,.
\end{equation}
A linear glueball spectrum $m_n^2\sim n$ is reproduced for $\alpha=2$.

The above requirements are met by a potential of the form~\cite{Gursoy:2009jd}
\begin{equation}\label{eq:V dilaton appendix}
    V(\lambda) = \frac{12}{\ell^2} \left\{ 1 + V_0\lambda + V_1 \lambda^{4/3} \left[\log(1+V_2\lambda^{4/3}+V_3\lambda^2)\right]^{1/2} \right\} \,.
\end{equation}
The parameters $V_0$ and $V_2$ are fixed by the YM $\beta$ function:
\begin{equation}\label{eq:V0V2}
    V_0 = \frac{8}{9}\beta_0 = \frac{8}{9}\frac{22}{3(4\pi)^2} \,, \quad V_2 = \beta_0^4 \left(\frac{23+36 b}{81 V_1}\right)^2 \,,
\end{equation}
with%
\footnote{In general, Eq.~(\ref{eq:V0V2}) should be written in terms of the coefficients $b_0,b_1$ of the UV expansion of the $\beta$-function of $\lambda$, Eq.~(\ref{eq:beta function}). Those are related by an arbitrary rescaling to $\beta_0,\beta_1$ of the 't Hooft coupling $\beta$-function, and in particular $b_1/b_0^2 = \beta_1/\beta_0^2$. Here we use that freedom to fix $b_0 = \beta_0$~\cite{Gursoy:2009jd}.}
\begin{equation}
    \beta_0 = \frac{22}{3(4\pi)^2}\,, \qquad \text{and} \qquad b= \frac{\beta_1}{\beta_0^2}= \frac{51}{121} \,,
\end{equation}
so that in the UV $\lambda\to0$
\begin{equation}\label{eq:V dilaton UV}
    V(\lambda) \simeq \frac{12}{\ell^2}\left( 1+\frac{11}{27\pi^2} \lambda
    + \left(\frac{23}{81}\beta_0^2+\frac{4}{9}\beta_1\right) \lambda^2
    + \frac{81 V_1^2 V_3}{46 \beta_0^2+72 \beta_1} \lambda ^{8/3} \right)+O\left(\lambda ^3\right) \,.
\end{equation}
The parameters $V_1,V_3$ control the deviation of $V(\lambda)$ from the model-independent UV expansion, coming from the logarithm in Eq.~\eqref{eq:V dilaton appendix}.

\medskip

At finite temperature, compactifying the time dimension on a circle of length $1/T$, the gravity theory possesses the two types of solutions discussed in the main text:
\begin{description}
    \item[Thermal gas solution:]
    \begin{equation}
        ds^2 = b_0^2(r) (dr^2 + dt^2 +d\vec x^2) \,, \quad \lambda_0(r)\,, \qquad r\in(0,\infty)
    \end{equation}
    This solution describes a thermal excitation above the vacuum, from which it inherits properties of confinement, glueball spectrum, etc.
    \item[Black hole solutions:]
    \begin{equation}
        ds^2 = b^2(r) \left(\frac{dr^2}{f(r)} + f(r) dt^2 +d\vec x^2\right) \,, \quad \lambda(r)\,, \qquad r\in(0,r_h)
    \end{equation}
    These solutions are characterized by the presence of a horizon at finite $r_h$ where $f(r_h)=0$ and $\dot f(r_h)<0$, corresponding to a deconfined phase.
    Thermal equilibrium and regularity at the horizon imply
    \begin{equation}\label{eq:T=Th appendix}
        T = T_h \equiv \frac{|\dot f(r_h)|}{4\pi} \,.
    \end{equation}
\end{description}

The UV asymptotics ($r\to0$) of the solution are given by
\begin{align}
    \label{eq:b0 UV}
    b_0(r) & = \frac{\ell}{r} \left[ 1+ \frac{4}{9}\frac{1}{\log r\Lambda} - \frac{4}{9}\frac{\log(-\log r\Lambda)}{\log^2 r\Lambda} + \dots \right] \\
    \label{eq:lambda0 UV}
    b_0 \lambda_0(r) & = -\frac{1}{\log r\Lambda} - b \frac{\log(-\log r\Lambda)}{\log^2 r\Lambda} + \dots \\
    \label{eq:b UV}
    b(r) & = b_0(r) \left[1 + \mathcal{G}\frac{r^4}{\ell^3} + \dots\right] \\
    \label{eq:lambda UV}
    \lambda(r) & = \lambda_0(r) \left[1+\frac{45}{8}\mathcal{G} \frac{r^4\log r\Lambda}{\ell^3} + \dots \right] \\
    \label{eq:f UV}
    f(r) & = 1 - \frac{C}{4}\frac{r^4}{\ell^3} + \dots
\end{align}
where $C$ and $\mathcal{G}$ are constants that depend only on the temperature. In the second line, $b=b_1/b_0^2$ and $b_0,b_1$ are the first two $\beta$-function coefficients, which we set equal to $\beta_0,\beta_1$ using the rescaling invariance discussed above. We will distinguish below between the constant $b_0$ and the scale factor $b_0(r)$.

The scale $\Lambda$ is the only physical integration constant of the theory at $T=0$, corresponding to the strong coupling scale in QCD. Its value can be derived as
\begin{equation}\label{eq:Lambda asymptotics}
    \Lambda \ell = b_0(r) \exp\left(-\frac{1}{b_0\lambda_0}\right) (b_0\lambda_0)^{-b} +\dots\,,
\end{equation}
where the RHS is, in the UV, a constant independent of the choice of $r\,,$ up to contributions that vanish in the limit $r \to 0$.
Under the conditions discussed above on the potential $V(\lambda)$, $\forall r_h$ the BH solution is unique and has the same UV asymptotics as the zero-temperature one.

The radial coordinate $r$, which corresponds to the RG scale in the holographic picture, has an arbitrary normalization. To get rid of this redundancy, it is convenient to work in the \textit{dilaton frame}, in which we use $\lambda$ (or, equivalently, $\Phi$) as a coordinate for the fifth dimension and express all other quantities as a function of it. This is possible because $\lambda(r)$ is monotonically growing, with $\lambda(r)\to0$ for $r\to0$.
The problem of solving the equations of motion can be simplified by introducing the two variables
\begin{equation}
    X(\lambda) = \frac{1}{3} \frac{d\log\lambda}{d \log b(\lambda)}\,,\qquad
    Y(\lambda)
    = \frac{1}{4} \frac{d\log f}{d\lambda} \left(\frac{d\log b(\lambda)}{d\lambda}\right)^{-1} \,.
\end{equation}
In terms of $X,Y$, the equations of motion simplify to a system of first-order differential equations, replacing the set of Einstein and Klein-Gordon equations:
\begin{align}
    \frac{dX}{d\Phi} & = -\frac{4}{3}(1-X^2+Y)\left(1+\frac{3}{8X}\frac{d\log V}{d\Phi}\right) \, \\
    \frac{dY}{d\Phi} & = -\frac{4}{3}(1-X^2+Y) \frac{Y}{X} \,.
\end{align}
Boundary conditions for $X,Y$ are set in the IR by demanding regularity:
\begin{equation}
    X_0(\lambda) = -\frac{1}{2} - \frac{3}{16\log{\lambda}} \,,\qquad \lambda\to \infty
\end{equation}
for the thermal gas solution and, for the black hole one,
\begin{align}
    X(\Phi) & = -\frac{4}{3}Y_h + X_1(\Phi_h-\Phi) + \mathcal{O}((\Phi_h-\Phi)^2) \,,\qquad\Phi\to\Phi_h\\
    Y(\Phi) & = \frac{Y_h}{\Phi_h-\Phi} + Y_1 + \mathcal{O}(\Phi_h-\Phi) \,,\qquad\Phi\to\Phi_h
\end{align}
with%
\footnote{The coefficient $9/128$ in the first term of $Y_1$ differs from the $9/64$ of Ref.~\cite{Gursoy:2008za}. The difference is irrelevant, since at the horizon $Y(\Phi)$ is dominated by the diverging term $Y_h/(\Phi_h-\Phi)$.}
\begin{align}
    Y_h & = \frac{9}{32}\frac{V'(\Phi_h)}{V(\Phi_h)}\\
    X_1 & = \frac{3}{16}\left(\frac{V''(\Phi_h)}{V(\Phi_h)} - \frac{V'(\Phi_h)^2}{V(\Phi_h)^2}\right)\\
    Y_1 & = \frac{9}{128}\left(\frac{V''(\Phi_h)}{V(\Phi_h)} - 2\frac{V'(\Phi_h)^2}{V(\Phi_h)^2}\right) - 1
\end{align}

The thermal gas metric (confined phase) is distinguished from the zero temperature one only by the compactified time coordinate, and it corresponds to the solution $X(\lambda)=X_0(\lambda)$, $Y(\lambda)=0$, while the solution $X(\lambda),Y(\lambda)\neq0$ describes the black hole metric (deconfined phase).
The metric functions $b(\lambda)$ and $f(\lambda)$, as well as the radius $r(\lambda)$, can be obtained by integrating $X,Y$ as follows:%
\begin{align}
    \label{eq:b0 lambda}
    b_0(\lambda)&=b_0(\lambda_0) \exp\left[ \frac{1}{3}\int_{\lambda_0}^\lambda \frac{d\tilde{\lambda}}{\tilde\lambda X_0(\tilde\lambda)} \right]\\
    \label{eq:b lambda}
    b(\lambda)&=b(\lambda_0) \exp\left[\frac{1}{3}\int_{\lambda_0}^\lambda \frac{d\tilde{\lambda}}{\tilde\lambda X(\tilde\lambda)}\right]\\
    \label{eq:f lambda}
    f(\lambda)&=\exp\left[\frac{4}{3}\int_0^\lambda\frac{d\tilde{\lambda}}{\tilde{\lambda}}\frac{Y}{X}\right]           
\end{align}
where, with a slight abuse of notation, by $f(\lambda)$ we actually mean $f(r(\lambda))$, and similarly for $b_0(\lambda),b(\lambda)$.
The point $\lambda_0$ is an arbitrary point at which the normalization $b_0(\lambda_0)$, $b(\lambda_0)$ is fixed.

\medskip

Important information on the thermodynamics comes from the UV behaviour of $X,Y$, which is related to that of Eqs.~(\ref{eq:b0 UV})-(\ref{eq:f UV}). Expanding $X(\lambda) = X_0(\lambda) + \delta X(\lambda)$ one obtains
\begin{align}
    \label{eq:Y UV}
    Y(\lambda) & \approx \mathbf{Y_0}\,  e^{-\frac{4}{b_0\lambda}} (b_0\lambda)^{-4b}\\
    X_0(\lambda) & \approx -\frac{b_0}{3} \lambda - \frac{b_1}{3} \lambda^2\\
    \label{eq:dX UV}
    \delta X(\lambda) & \approx \left[\frac{\mathbf{Y_0/2-\mathbf{C_0}}}{X_0(\lambda)} + \mathbf{C_0}X_0(\lambda)\right] e^{-\frac{4}{b_0\lambda}} (b_0\lambda)^{-4b} \,,
\end{align}
where $\delta X$ solves the differential equation
\begin{equation}
    \lambda\frac{d\,\delta X}{d\lambda} = \delta X \left[ \frac{4}{3X_0}(X_0^2-1) + \frac{X_0^2+1}{X_0^2 - 1} \frac{\lambda}{X_0} \frac{d X_0}{d\lambda} \right] + \frac{\lambda}{1-X_0^2}\frac{d X_0}{d\lambda} Y
\end{equation}

The constants $\mathbf{Y_0}$, $\mathbf{C_0}$ can be used to derive thermodynamic functions. Here we only use $\mathbf{Y_0}$ for the temperature, as explained in Sec.~\ref{sec:T}. In practice, extracting their values from the numerical solution of the equation of motion is not straightforward: the asymptotic forms are reached pretty slowly in the UV, where the functions are made extremely small by the negative exponential.
We adopted the following strategy, which allows a stable numerical solution. We solve the equation of motion down to small values of $\lambda\sim 10^{-7} - 10^{-5}$. We then evaluate Eqs.~(\ref{eq:Y UV})-(\ref{eq:dX UV}) at $\lambda=\lambda_0$, taking $\lambda_0$ as small as possible to be in the UV asymptotic region, but not too small because, going much further in the UV, the numerical solution becomes unstable. We found that $\lambda_0 = 10^{-2}$ is a good compromise, and the asymptotics is matched better than for the point $\lambda_0 = 0.04$ suggested in Ref.~\cite{Gursoy:2009jd}. Working this way, we were able to compute $\mathbf{Y_0}$ and thus the temperature as a function of $\lambda_h$, while using Eq.~(\ref{eq:dX UV}) did not lead to reliable results for $\mathbf{C_0}$.

We choose for the BH solution $b(\lambda_0) = 1$. This choice leads to an arbitrary value of $\Lambda$ from Eq.~(\ref{eq:Lambda asymptotics}), which reflects itself in the normalization of all dimensionful quantities, in particular the thermodynamic variables. This problem is overcome by working with normalized quantities such as $F/T^4$, $s/T^3$, etc.

\begin{figure}
    \centering
    \includegraphics[width=0.3\linewidth]{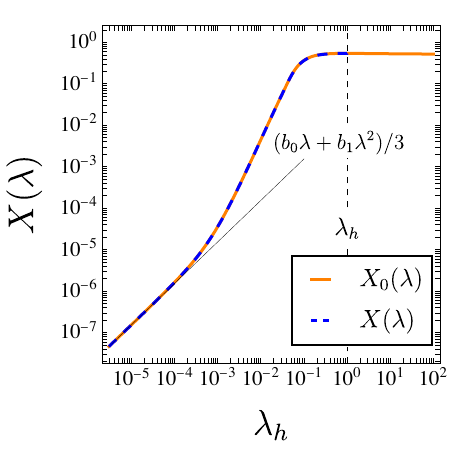}
    \includegraphics[width=0.3\linewidth]{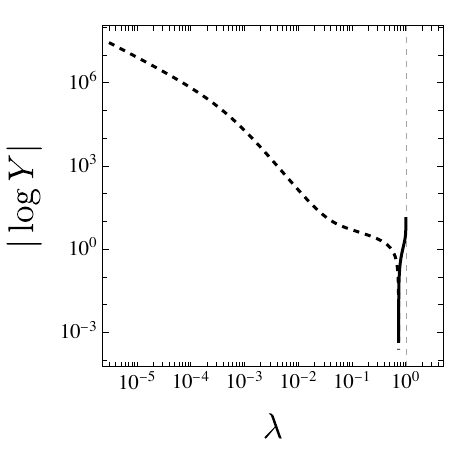}\\
    \includegraphics[width=0.3\linewidth]{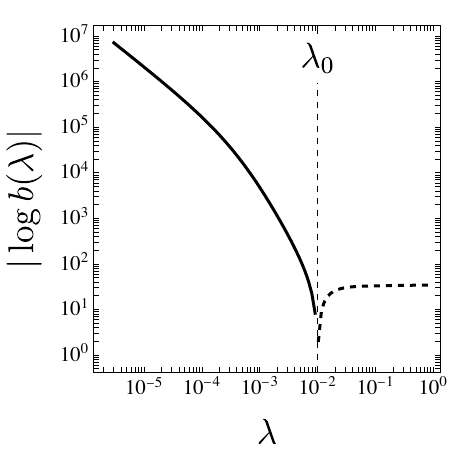}
    \includegraphics[width=0.3\linewidth]{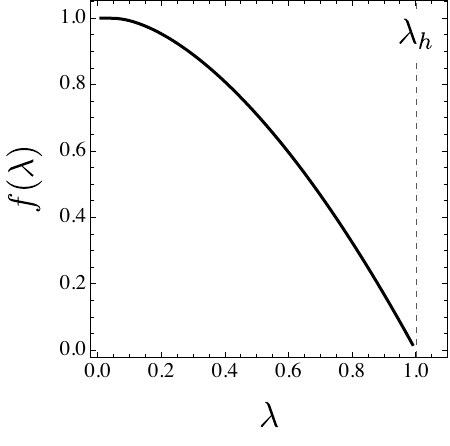}
    \caption{Solution of the equations of motion for $X(\lambda),Y(\lambda)$, and metric functions $b(\lambda),f(\lambda)$. The solution is obtained for the 3P parameter point, and with $\lambda_h=1$, $\lambda_0=10^{-2}$, $b(\lambda_0)=1$. The plot of $X(\lambda)$ compares $X(\lambda)$ and $X_0(\lambda)$ with their UV asymptotic form. In the plots of $\log Y$ and $\log b$ we use a dashed line to indicate that its logarithm is negative.}
    \label{fig:solution eom}
\end{figure}

\medskip

To conclude this section, we discuss how the radial coordinate $r$ is related to $\lambda$.
From the definition of the $X$ variable one obtains
\begin{equation}
    \frac{dr}{d\Phi} = -\frac{1}{3|X|} \frac{b}{\dot b} \equiv \frac{q}{3|X|}
\end{equation}
and thus
\begin{equation}
    r = - \int_0^\lambda \frac{d\lambda'}{\lambda'} \frac{q}{3X} \,.
\end{equation}
The auxiliary variable $q$ can be obtained by integrating the equation
\begin{equation}
    \frac{d\log q}{d\Phi} = \frac{4}{3}X - \frac{1}{3X}
\end{equation}
from the UV boundary or from the horizon.
At $\lambda\to 0$, $q\,b\to\ell$. Integrating $\frac{d\log(q\,b)}{d\lambda}$, we obtain
\begin{equation}
    q(\lambda) = \frac{\ell}{b(\lambda)}\exp\left(\frac{4}{3}\int_0^\lambda \frac{d\lambda'}{\lambda'} X(\lambda') \right)
\end{equation}
and hence
\begin{equation}\label{eq:r lambda gursoy}
    r(\lambda) = -\frac{\ell}{3} \int_0^\lambda \frac{d\lambda'}{\lambda'} \frac{1}{b(\lambda')X(\lambda')} \exp\left(\frac{4}{3} \int_0^{\lambda'} \frac{d\lambda''}{\lambda''} X(\lambda'') \right) \,.
\end{equation}
An analogous expression holds at $T=0$ for $r_0(\lambda)$, with $X,b$ replaced by $X_0,b_0$.%
\footnote{Our expressions of $r,r_0$ differ from those reported in Ref.~\cite{Gursoy:2008za}, Eqs.~(H.24)-(H.28), due to a possible typo in that paper. We thank Bruno Missoni for pointing that out.}

Equation~\eqref{eq:r lambda gursoy} turns out to be challenging to evaluate numerically. A more convenient strategy is to integrate $q$ from the horizon, rewriting
\begin{equation}
    q = -\frac{3\dot f}{b^2 V} \frac{1-X^2+Y}{Y}
\end{equation}
which, at the horizon, with $Y\to\infty$, becomes
\begin{equation}
    q_h = -\frac{3\dot f_h}{b^2_h V(\lambda_h)} = \frac{12\pi T_h}{b^2_h V(\lambda_h)} \,. 
\end{equation}
One then gets
\begin{equation}
    q(\lambda) = q_h  \exp \left(\int_{\lambda_h}^\lambda \frac{d\lambda'}{\lambda'}\frac{4X^2-1}{3X}\right)
\end{equation}
and
\begin{equation}\label{eq:r lambda horizon}
    r(\lambda) = -\int_0^\lambda \frac{d\lambda'}{\lambda'} \frac{q}{3X} =
    - \frac{12\pi T_h}{b^2_h V(\lambda_h)} \int_0^\lambda \frac{d\lambda'}{3\lambda' X}  \exp \left(\int_{\lambda_h}^{\lambda'} \frac{d\lambda''}{\lambda''}\frac{4X^2-1}{3X}\right)
\end{equation}
This expression will be useful for evaluating the kinetic term in Sec.~\ref{sec:kinetic term} below.

\section{Polyakov loop}\label{sec:polyakov_loop}

\begin{figure}
    \centering
    \includegraphics[height=6.5cm]{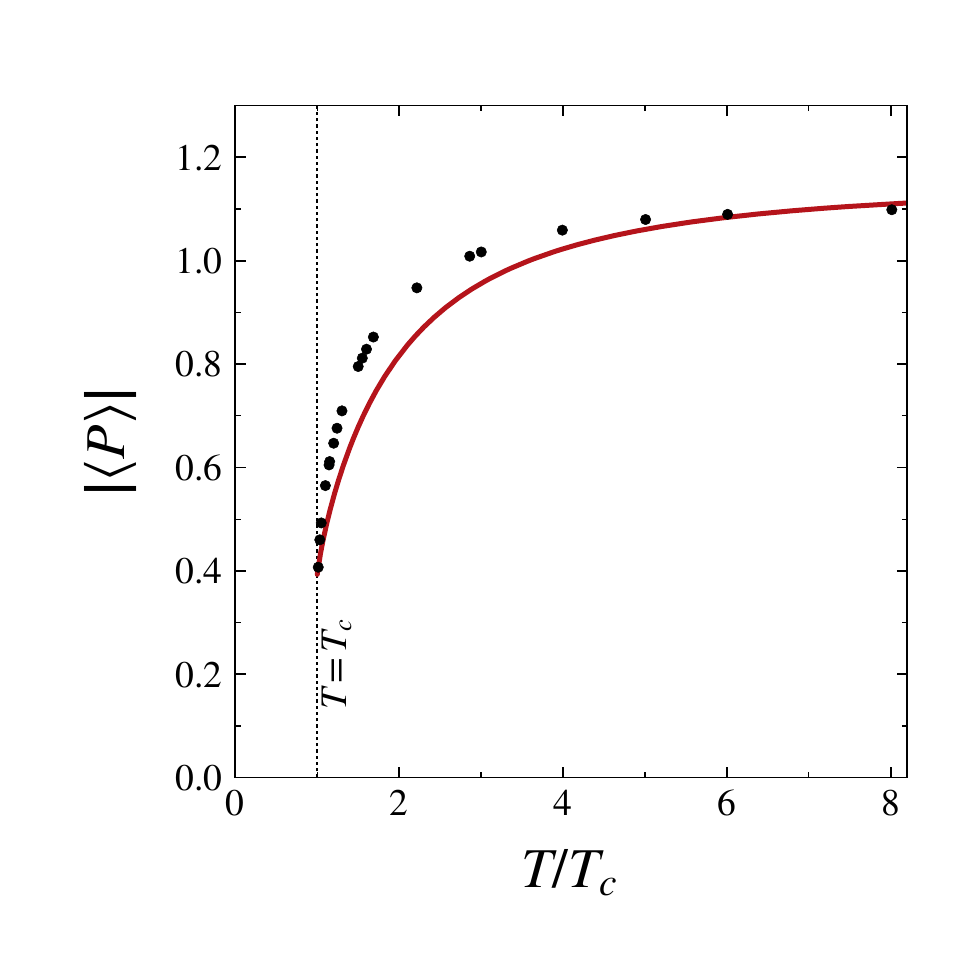}
    \caption{Expectation value of the Polyakov loop as a function of $T/T_c$ in the fundamental representation. We highlight the value at the critical temperature, illustrating its role as an order parameter. The plot is obtained for the 3P parameter point and includes lattice data from \cite{Gupta:2007ax}.}
    \label{fig:Polyakov Loop}
\end{figure}

The vacuum expectation value of the Polyakov loop is the conventional order parameter for the confinement--deconfinement transition in pure Yang--Mills theories. Its discontinuity at $T_c$ signals a first-order phase transition (FOPT) for $N_c\geq 3$ \cite{Lucini:2012gg,Dumitru:2003hp,Shuryak:2018fjr}. The Polyakov loop can also be computed holographically~\cite{Noronha:2009ud, Noronha:2010hb}. Here, we estimate its renormalized expectation value in IHQCD and compare the result with lattice data from \cite{Gupta:2007ax}, as shown in Fig.~\ref{fig:Polyakov Loop}.
Following Ref.~\cite{Noronha:2009ud}, we define the renormalized Polyakov loop $|\langle\mathcal{P}\rangle|$ as
\begin{equation}
    \log|\langle\mathcal{P}\rangle(T)| = -\frac{F_Q(T)}{T} \,,
\end{equation}
where $F_Q(T)$ is the renormalized free energy of a single, static, heavy quark, described by a Nambu-Goto string wrapped around the time direction.
The action of the latter is obtained as
\begin{equation}\label{eq:FQ static quark action}
    F_Q(T) = T_f\int_0^{r_h} dr \, b^2(r) \lambda^{4/3}(r) \,.
\end{equation}
The fundamental string tension $T_f$ can be obtained from the confining string tension $\sigma$ as
\begin{equation}
    \sigma = T_f \, b^2(r_*) \lambda^{4/3}(r_*) \,,
\end{equation}
where $r_*$ is the point at which the string-frame scale factor $b^2(r) \lambda^{4/3}(r)$ has its minimum, and $\sigma$ is obtained on the lattice~\cite{Athenodorou:2021qvs,Lucini:2012wq,Lucini:2012gg}. Hence for the 3P benchmark point, we find $T_{f}\ell^2=4.88$ for the fundamental string tension.
The integral in Eq.~\eqref{eq:FQ static quark action} has a temperature-independent UV divergence. One could renormalize it by subtracting the corresponding thermal gas quantity. We instead regularize it with an arbitrary UV cutoff and define $F_Q(T)$ up to an additive constant $F_Q(T)+ C$. Correspondingly, $|\langle\mathcal{P}\rangle(T)|$ is defined up to a normalization, which we will fix by matching one lattice point.

For computing $F_Q(T)$ we use the prescription of Ref.~\cite{Noronha:2009ud}, expressed in our metric conventions and in terms of $\lambda_h$. This prescription provides an approximate relation between the heavy-quark free energy and the thermodynamic properties of the black-hole background. In particular, in our notation we obtain
\begin{equation}\label{eq:noronha}
    \frac{\mathrm{d}F_Q(T)}{\mathrm{d}T}
    = - \frac{4\pi T_{f}\lambda_h^{4/3}(T)}
    {V(\lambda_h(T))c_s^2(T)}\,,
\end{equation}
where $V(\lambda_h)$ is the dilaton potential and $c_s^2(T)$ is the squared speed of sound.
For numerical evaluation, we introduce the dimensionless temperature and heavy-quark free energy,
\begin{equation}
    \tau(\lambda_h)=\frac{T(\lambda_h)}{T_c},
    \qquad
    \mathcal{F}_Q(\lambda_h)
    =\frac{F_Q(\lambda_h)}{T_c}\,,
\end{equation}
such that $|\langle\mathcal{P}\rangle(\tau)|=\exp[-\mathcal{F}_Q(\tau)/\tau]$. Using the chain rule and $c_s^2 = (d\log T)/(d\log s)$, Eq.~\eqref{eq:noronha} can be rewritten as
\begin{equation}\label{eq:dimlessNoronha}
    \frac{\mathrm{d}\mathcal{F}_Q}
    {\mathrm{d}\lambda_h}
    =-\frac{4\pi T_f\lambda_h^{4/3}}
    {V(\lambda_h)}
    \tau(\lambda_h)
    \frac{\mathrm{d}\log s}{\mathrm{d}\lambda_h}\,.
\end{equation}
Integrating Eq.~\eqref{eq:dimlessNoronha}, the Polyakov loop can be expressed as

\begin{equation}\label{eq:polyakov_integral}
    \log|\langle\mathcal{P}\rangle(\lambda_h)|
    =\frac{1}{\tau(\lambda_h)}
    \Bigg[C
    +4\pi T_f
    \int_{\tilde\lambda_h^{\rm ref}}^{\lambda_h}
    \mathrm{d}\tilde\lambda_h\,
    \frac{\tilde\lambda_h^{4/3}}
    {V(\tilde\lambda_h)}
    \tau(\tilde\lambda_h)
    \frac{\mathrm{d}\log s(\tilde\lambda_h)}
    {\mathrm{d}\tilde\lambda_h}
    \Bigg]\,,
\end{equation}
where $\tilde\lambda_h^{\rm ref}$ is the arbitrary UV cutoff.
Following \cite{Noronha:2009ud}, we fix the integration constant in the heavy-quark free energy by matching $|\langle\mathcal{P}\rangle(\lambda_h)|$ to the lattice data point closest to $T_c$ from above.
Consequently, the temperature dependence away from the reference point constitutes the non-trivial prediction of the holographic calculation. We evaluate Eq.~\eqref{eq:polyakov_integral} using the temperature and entropy density obtained from the Big BH branch of the 3P background. As shown in Fig.~\ref{fig:Polyakov Loop}, the holographic result captures the rapid increase of the Polyakov loop immediately above $T_c$, followed by a slower evolution at higher temperatures. The agreement with lattice data is moderate near the transition and at intermediate temperatures, while the holographic prediction eventually overshoots the lattice results at higher $T$.

Finally, Eq.~\eqref{eq:noronha} exhibits an interesting behaviour as $T\rightarrow T_{\min}^{+}$, where $c_s^2\rightarrow 0$. Although the Polyakov loop remains finite, its temperature derivative becomes singular, reflecting the turning point of the BH branch and the associated thermodynamic instability. The dimensionless formulation of Eq.~\eqref{eq:dimlessNoronha} avoids this singularity in the integrand, making it particularly useful for estimating the Polyakov loop within IHQCD.

\section{Effective Tunnelling Action}\label{sec:effective tunnelling action}

In this section, we will show how to derive the effective action for the order parameter $\lambda_h$, which we use to obtain the thermal tunnelling rate, following Ref.~\cite{Bigazzi:2020phm}. We will assume spherical bubbles with $\lambda_h$ depending on the 3-space radius $\rho=\sqrt{\vec x^2}$.

If the order parameter varies freely, the temperature condition at the BH horizon $T=T_h$ is violated. This induces a conical singularity, that needs to be regularized and included in the action~\cite{Creminelli:2001th}. If $\lambda_h(\rho)$ is not constant, there is the additional complication that, if the metric ansatz is not chosen wisely, the singularity is not of the conical type. Therefore we start our discussion from the conical singularity of the BH solution.
After that, we will construct the TG solution imposing the conditions at the cut-off, Eqs.~\eqref{eq:lambda0lambda cutoff}-\eqref{eq:beta cutoff}.
Finally, we will use these two to compute the effective potential and give a reasonable ansatz for the kinetic term.

\subsection{Effective Potential for $T=T_h$}

We start from the effective potential on a BH solution of the equations of motion, defined by $T=T_h$. This is nothing other than the free energy difference between the BH and the TG solutions, which was written already in Eq.~\eqref{eq:free energy}.
In this section, we obtain this result directly without using thermodynamics, looking at the UV behaviour. This is similar to Ref.~\cite{Gursoy:2008za}, but we start from a change of coordinates that will be useful in the following.

We need to evaluate the classical action of the system on a particular field and metric configuration:
\begin{align}\label{eq:classical action}
\mathcal{S} = & - M_{Pl}^3 N_c ^2 \int \de^5 x \sqrt{g} \left[ R - \frac{4}{3}(\partial \Phi)^2+ V(\Phi) \right] + 2 M_{Pl}^3 N_c^2 \int_{\partial M} \de^4 x  \sqrt{h} K + \mathcal{S}_\mathrm{ct} \,,
\end{align}
where the second piece is the Gibbons-Hawking action computed on the boundary surface and the last one is the counterterm action.  The latter cancels when subtracting the thermal gas contribution.

Taking the trace of the Einstein equations,  the Ricci scalar becomes
\begin{equation}\label{eq:R trace einstein}
R = \frac{4}{3} (\partial\Phi)^2 - \frac{5}{3} V(\Phi) \,,
\end{equation}
and the action simplifies to 
\begin{equation}\label{eq:action eom}
\mathcal{S} = \frac{2}{3} M_P^3 N_c ^2 \int \de^5 x \sqrt{g} \, V(\Phi)
+ 2 M_P^3 N_c^2 \int_{\partial M} \de^4 x  \sqrt{h} K \,.
\end{equation}
Equation~(\ref{eq:action eom}) is valid everywhere except, in the BH case, on the regularized tip of the cone, the action of which has to be added separately.

The Einstein equations can be used to further simplify the first term. Being interested in the effective potential $V_\mathrm{eff}(\lambda_h)$, we can neglect the $\vec x$ dependence of $b, f, g_{\mu\nu}$ and all derivatives $\partial_\rho$ in the equations of motion. One can use the equations of motion for constant $r_h$, derived in App.~A of Ref.~\cite{Gursoy:2008za}:
\begin{align}
    6\frac{\dot b^2}{b^2} + 3\frac{\ddot b}{b} + 3 \frac{\dot b}{b}\frac{\dot f}{f} & = \frac{b^2}{f}V \\
    6\frac{\dot b^2}{b^2} - 3\frac{\ddot b}{b} & = \frac{4}{3}\dot\Phi^2 \\
    \frac{\ddot f}{\dot f} + 3 \frac{\dot b}{b} & = 0 \,.
\end{align}
The equations of motion for the thermal gas case are the same, setting $f=1$.
We now need to work explicitly with the BH and the TG metrics.
For the BH, we simply use the one from Eq.~\eqref{eq:BH metric}:
\begin{equation}\label{eq:BH metric appendix}
    ds^2 = b^2(r) \left(\frac{dr^2}{f(r)} + f(r) dt^2 +d\vec x^2\right) \,.
\end{equation}
For the thermal gas we need to be more careful.
The conditions~\eqref{eq:V3 cutoff}-\eqref{eq:beta cutoff} are satisfied if one uses the same set of coordinates for the BH and the TG metric, but slightly modifying the TG metric in such a way that the length of the time circle and the physical volume corresponding to a coordinate volume $d^3x$ are the same.
Thus, we write the TG metric as follows:
\begin{equation}\label{eq:TG}
d s^2 = b_0^2(r) \left( d r^2 - \frac{b(\tilde\epsilon)^2}{b_0(\epsilon)^2}f(\tilde\epsilon) \, d t^2 + \frac{b(\tilde\epsilon)^2}{b_0(\epsilon)^2} \, d\vec x^2 \right)
\end{equation}
where $\tilde\epsilon$ is given in Eq.~\eqref{eq:deltaepsilon}: $\tilde\epsilon = \epsilon + 45 \,\mathcal{G} \, \epsilon^5 (\log \epsilon \Lambda)^2 / (8\ell^3)\,.$
Notice that, assuming the dilaton $\Phi_0$ only depends on $r$, the equations of motion for $\Phi_0$ and thus their solution are not affected by the new metric.

The Einstein-Hilbert (bulk) term of Eq.~(\ref{eq:action eom}) is a total derivative (\cite{Gursoy:2008za}, App.~C)
\begin{align}\label{eq:EH,BH}
\mathcal{S}_\mathrm{EH, BH}^{r_h'=0} =
\frac{2}{3} M_{Pl}^3 N_c ^2 \int \de^5 x \sqrt{g} \, V(\Phi) & =
2 M_{Pl}^3 N_c ^2 \, \beta  \int \de^3 x \int_{\tilde\epsilon}^{r_h} \de r \frac{d}{d r} (f \, b^2 \, \dot b )  \nonumber \\
& =
- 2 M_{Pl}^3 N_c ^2 \, \beta  \int \de^3 x f(\tilde\epsilon) \, b(\tilde\epsilon)^2 \, \dot b(\tilde\epsilon) 
\end{align}
for the BH and
\begin{align}\label{eq:EH,TG}
\mathcal{S}_\mathrm{EH, TG}^{r_h'=0} & =
2 M_{Pl}^3 N_c ^2 \, \beta  \int \de^3 x \, \frac{b(\tilde\epsilon)^4 f(\tilde\epsilon)^{1/2}}{b_0(\epsilon)^4} \int_{\epsilon}^{\infty} \de r \frac{d}{d r} ( b_0^2 \, \dot b_0 ) = \nonumber\\
& = - 2 M_{Pl}^3 N_c ^2 \, \beta  \int \de^3 x \, \frac{b(\tilde\epsilon)^4 f(\tilde\epsilon)^{1/2}}{b_0(\epsilon)^2} \, \dot b_0(\epsilon) 
\end{align}
for the TG, where the contribution at $r\to\infty$ vanishes as the singularity is of a ``good'' type~\cite{Gursoy:2008za}.

The Gibbons-Hawking term is computed as follows. One starts by defining the boundary manifold as $F = 0$ with $F = \epsilon - r$ in the thermal gas case and $F = \tilde\epsilon(r_h(\rho)) - r$ for the black hole.  Then the definition of the outgoing normal vector follows: $n_\alpha = \partial_\alpha F$.
The trace of the extrinsic curvature $K$ is defined as
$ K = - \nabla_\alpha n^\alpha$,
where $\nabla$ is a covariant derivative.
We then obtain the Gibbons-Hawking action
\begin{equation}\label{eq:GH,BH}
\mathcal{S}_\mathrm{GH, BH}^{r_h'=0} = M_{Pl}^3 N_c^2 \beta \int \de^3 x \, b(\tilde\epsilon)^2 \left(8 f(\tilde\epsilon) \dot b(\tilde\epsilon)+b(\tilde\epsilon) \dot f(\tilde\epsilon)\right) \,,
\end{equation}
for the black hole and
\begin{equation}\label{eq:GH,TG}
\mathcal{S}_\mathrm{GH, TG}^{r_h'=0} = 8 M_{Pl}^3 N_c^2 \beta \int \de^3 x \,
\frac{\dot b_0(\epsilon ) b(\tilde\epsilon)^4 \sqrt{f(\tilde\epsilon)}}{b_0(\epsilon)^2} \,,
\end{equation}
in the thermal gas case.  Note that these two equations do not match exactly those of Ref.~\cite{Gursoy:2008za}, because of the different definition of $\epsilon, \tilde\epsilon$ and of the 3-space coordinate rescaling.  Anyway, taking the difference, we find the same result.

\medskip

Finally, the effective action for $r_h'=0$ is
\begin{align}
    \left. \mathcal{S}_\mathrm{eff}^{r_h'=0} \right|_{T=T_h} & = 
    \mathcal{S}_\mathrm{BH}^{r_h'=0} - \mathcal{S}_\mathrm{TG}^{r_h'=0}
    = M_{Pl}^3 N_c^2 \beta \int \de^3 x \, \left( 15 \mathcal{G}(r_h) - \frac{C(r_h)}{4} \right)
\end{align}
where $\mathcal{S}_\mathrm{BH}^{r_h'=0}$ is obtained as the sum of Eqs.~(\ref{eq:EH,BH}), (\ref{eq:GH,BH}) and (\ref{eq:cap action}), and $\mathcal{S}_\mathrm{TG}^{r_h'=0}$ is the sum of Eqs.~(\ref{eq:EH,TG}), (\ref{eq:GH,TG}).
The last step was obtained by expanding the functions $b,b_0,f,\tilde\epsilon$ as in Eqs.~(\ref{eq:b0 UV}), and (\ref{eq:deltaepsilon}).
This result matches the one obtained in Ref.~\cite{Gursoy:2008za}.

\subsection{Conical Singularity for $T\neq T_h$} \label{sec:conical singularity}

\begin{figure}[t]
\centering
\includegraphics[height=.35\textwidth]{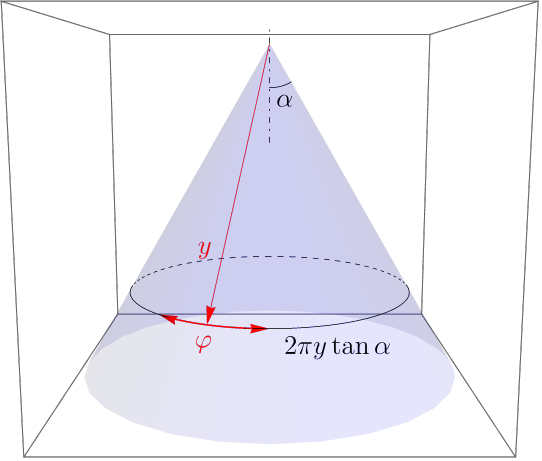}
\includegraphics[height=.35\textwidth]{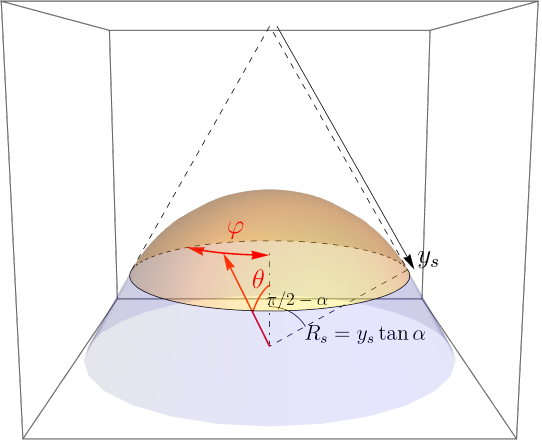}
\caption{Visualization of the cone singularity at the BH horizon and of its regularization by means of a spherical cap.}
	\label{fig:cone}
\end{figure}

When $\lambda_h$ is left free to vary at constant $T$, the horizon condition $T=T_h$ is violated, and the manifold develops a conical singularity.
The starting point is, again, the BH metric in Eq.~\eqref{eq:BH metric}:
\begin{equation}\label{eq:BH metric appendix 2}
    ds^2 = b^2(r) \left(\frac{dr^2}{f(r)} + f(r) dt^2 +d\vec x^2\right)
\end{equation}
We analyse its behaviour in the vicinity of the horizon, starting from the case of constant $r_h$.  We can expand $f, b$ as
\begin{equation}
    f(r) \approx \dot f_h(r-r_h) \,, \qquad b(r) \approx b_h \,,
\end{equation}
obtaining
\begin{equation}
    ds^2 = b_h^2\left(\frac{dr^{2}}{\dot f_h(r-r_h)} + \dot f_h(r-r_h) dt^{2} + (d\vec x)^2\right)\,.
\end{equation}
We can now define
\begin{align}
    y & = \frac{2b_h}{|\dot f_h|^{1/2}}\sqrt{r_h-r} \qquad \text{with } y>0 \,, \\ \label{eq:y}\
    \varphi & = 2\pi T t \qquad \text{with } 0<\varphi<2\pi \,, 
\end{align}
in terms of which the metric (restricting ourselves to the $r,t$ directions) is
\begin{equation}\label{eq:BH metric y}
    ds^2 = dy^2 + y^2 \left(\frac{\dot f_h}{4\pi T}\right)^2 d\varphi^2 = dy^2 + y^2 \left(\frac{T_h}{T}\right)^2 d\varphi^2\,.
\end{equation}
For $T_h<T$, this is the metric of a cone,  $y$ being the distance from the tip, $\varphi$ the angular direction and the  opening angle $\alpha$ of the cone is
\begin{equation}
    \sin\alpha = \frac{|\dot f_h|}{4\pi T} = \frac{T_h}{T}
\end{equation}
For $\sin\alpha = 1$ the singularity at the cone tip disappears, and the metric becomes flat.  Otherwise,  the metric can be regularized by cutting the cone surface close to the tip,  at some small $y_s$, and smoothly gluing a spherical cap of radius $R_s = y_s \tan\alpha$, as pictured in Fig.~\ref{fig:cone}.
In polar coordinates, the metric on the spherical cap is
\begin{equation}\label{eq:metric spherical cap}
h_{\mu\nu}^\mathrm{cone} = \operatorname{diag} \left( R_s^2,R_s^2\sin^2\theta,b(y)^2,b(y)^2,b(y)^2 \right) \,,
\end{equation}
with $0<\theta<\pi/2-\alpha$. 
The regularized region contributes to the total action as
\begin{equation}
    \mathcal{S}_\mathrm{cone}^{BH} = -M_{Pl}^3 N_c^2 \int d^5 x \sqrt{g} [\mathcal{R}-\frac{4}{3}(\partial\Phi)^2 + V(\Phi)] \,.
\end{equation}
The matter contribution is regular, and goes to zero as the cap is shrunk. The relevant term is the Einstein-Hilbert one,  which can be easily evaluated using 
\begin{equation}
\sqrt{g} = R_s^2\sin\theta b(y)^3\approx R_s^2\sin\theta \, b_h^3
\end{equation}
and
\begin{equation}
\mathcal{R}= 2/R_s^2 + \dots \,,
\end{equation}
where the dots are terms containing the derivatives $\partial_\theta b\propto R_s \to 0$.
The integral extends over the area of the spherical cap, which is $2\pi R_s^2 (1-\sin\alpha)$. The resulting action is thus
\begin{align}
    \mathcal{S}_\mathrm{cone,\,geom}^{BH}     & = -M_{Pl}^3 N_c^2 V_3 b_h^3 \,  \mathrm{Area} \, (2/R_s^2) = -4\pi M_{Pl}^3 N_c^2 V_3 b_h^3 \left( 1 - \frac{T_h}{T} \right) \,.
\end{align}

Clearly, the result should not depend on the shape of the cap used for regularization. Indeed, instead of the explicit derivation above we can write, for any smooth cap glued at a small $y=y_s$,
\begin{align}
    \mathcal{S}_\mathrm{cone,\,geom}^{BH} & = -M_{Pl}^3 N_c^2 \int d^5x \sqrt{g} \mathcal{R}_{(5)} \nonumber\\
    & \approx -M_{Pl}^3 N_c^2 V_3 b_h^3 \int d^2x \sqrt{g_{(2)}} \mathcal{R}_{(2)} \nonumber \\
    & = -M_{Pl}^3 N_c^2 V_3 b_h^3 \, 2 \times \left( 2\pi - \oint \, k_g \,ds \right)
\end{align}
where, in the last step, we applied the Gauss-Bonnet formula, where the Ricci scalar $\mathcal{R}_{(2)}$ is twice the Gauss curvature of the two-dimensional cap, $\chi=1$ its Euler characteristic, and $k_g = 1/y_s$ is the geodesic curvature of the cap's boundary (the constant $y=y_s$ circle). The last integral reads
\begin{equation}
    \oint \, k_g \,ds = \int_0^{2\pi} d\varphi \,y_s \frac{T_h}{T} \frac{1}{y_s} = 2\pi \frac{T_h}{T} \,,
\end{equation}
hence
\begin{equation}\label{eq:cap action}
    \mathcal{S}_\mathrm{cone,\,geom}^{BH} = - 4\pi M_{Pl}^3 N_c^2 V_3 b_h^3 \left( 1 - \frac{T_h}{T} \right)
\end{equation}
Recalling that the entropy is $S= 4\pi \, M_p^3 \, N_c^2 \, V_3 \, b^3(\lambda_h)$, the action is rewritten as
\begin{equation}\label{eq:cap action entropy}
    \mathcal{S}_\mathrm{cone,\,geom}^{BH} = - s V_3 \left( 1 - \frac{T_h}{T} \right)\,.
\end{equation}

What is new in IHQCD compared to Ref.~\cite{Bigazzi:2020phm} is that here $T_h$ can be larger than $T$: in the plot of the effective potential Fig.~\ref{fig:Veff}, $T_h>T$ when the colored $V_\mathrm{eff}$ line is above the dashed line of the free energy, i.e. for $\lambda_h$ smaller or larger than the values corresponding to the big BH and the small BH, respectively. In particular, the nucleated confined bubbles have $\lambda_h>\lambda_h^\mathrm{SBH}$, i.e. $T<T_h$: the bubble interior is colder than at equilibrium.
Fundamentally, this is due to the non-monotonic behaviour of $T_h(\lambda_h)$ (Fig.~\ref{fig:T}) and the existence of two BH branches: at fixed $T$, $T_h\to\infty$ at both $\lambda_h\to0$ and $\lambda_h\to\infty$, and $T_h<T$ only in a limited range.
For $T_h>T$ the regularized result Eq.~\eqref{eq:cap action} still holds thanks to the Gauss-Bonnet formula, although the cone visualization in Fig.~\ref{fig:cone} fails.

Adding Eq.~\eqref{eq:cap action} to the action computed above for $T=T_h$ we obtain
\begin{align}
    \mathcal{S}_\mathrm{eff}^{r_h'=0} & = \beta\int\de^3x \, V_\mathrm{eff}(\lambda_h) \nonumber\\
    & = M_{Pl}^3 N_c^2 \beta \int \de^3 x \, \left[ \left( 15 \mathcal{G}(r_h) - \frac{C(r_h)}{4} \right) -
    4 \pi b(\lambda_h)^3 \left( T - T_h \right) \right]
\end{align}

\subsection{Space-Dependent Horizon Position}

We now let $r_h$ be position-dependent,  $r_h(\rho)$, following the procedure described in Ref.~\cite{Bigazzi:2020phm}.  The coordinate $y$ in Eq.~(\ref{eq:y}) now depends on $\rho$:
\begin{equation}\label{eq:y rho}
y = \frac{2b_h(r_h(\rho))}{|\dot f_h(r_h(\rho))|^{1/2}}\sqrt{r_h(\rho)-r} \,.
\end{equation}
If we start from the metric of Eq.~(\ref{eq:BH metric appendix 2}) and perform the change of coordinates from $r$ to $y$,  the non-vanishing derivative $\partial_\rho y$ induces off-diagonal terms that are not present in Eq.~(\ref{eq:metric spherical cap}). The manifold is not a cone anymore, and the above discussion is not valid.
In order to have a tractable conical singularity, we start from the metric in Eq.~(\ref{eq:BH metric y}),  and perform the change of variable of Eq.~(\ref{eq:y}) with constant $r_h$, without restricting it to the region $r\to 
r_h$. We obtain
\begin{equation}
ds^2 = b(r)^2 \operatorname{diag} \left(
\frac{\mathcal{Q}^4}{4} \frac{y^2}{f(r)} , 
\frac{f(r)}{4 \pi ^2 T^2},
1,
\rho^2,
\rho^2 \sin^2\theta
\right) \,,
\end{equation}
with $\mathcal{Q} \equiv |\dot f_h|^{1/2} / b_h$.
Now we can promote $r_h\to r_h(\rho)$ and change  coordinates from $y$ to $r$ using Eq.~(\ref{eq:y rho}), obtaining the new metric $g_{\mu\nu}^\mathrm{BH}$ with entries
\begin{align}
g_{rr}^\mathrm{BH} & = \frac{b(r)^2}{f(r)} \nonumber \\
g_{tt}^\mathrm{BH} & = b(r)^2 f(r) \nonumber \\
g_{\rho\rho}^\mathrm{BH} & = b(r)^2 \left[ 1 + \frac{r_h'(\rho)^2}{f(r)} \left(\frac{  \mathcal{Q}(r_h) - 2(r_h - r) \mathcal{Q}'(r_h) }{\mathcal{Q}(r_h) } \right)^2 \right] \nonumber \\
g_{\rho r}^\mathrm{BH} = g_{r\rho}^\mathrm{BH} & = - b(r)^2 \, \frac{r_h'(\rho)}{f(r)} \, \frac{  \mathcal{Q}(r_h) - 2(r_h - r) \mathcal{Q}'(r_h)  }{ \mathcal{Q}(r_h) } \nonumber \\
g_{\theta\theta}^\mathrm{BH} & = b(r)^2 \rho^2 \nonumber \\
g_{\varphi\varphi}^\mathrm{BH} & = b(r)^2 \rho^2 \sin^2\theta \,,
\label{eq:BH metric varying rh}
\end{align}
where, once again,  we left implicit the dependence of $b(r), f(r)$ on $r_h$, which is now a function of $\rho$. Clearly, $g_{\mu\nu}^\mathrm{BH}$ reproduces the original ansatz for $r_h'\to0$.
This form of the metric will be useful for introducing the kinetic term in the effective action, in Sec.~\ref{sec:kinetic term} below.

Neglecting the $\rho$ dependence in the Einstein equations,  the asymptotic behaviour of Equations~(\ref{eq:b0 UV})-(\ref{eq:f UV}) is still valid,  and, in the UV,  the only dependence of $b(r), f(r)$ on $r_h(\rho)$ is through $\mathcal{G}(r_h)$ and $C(r_h)$. This is important because, as we are going to see, the UV behaviour of the metric is the only relevant entity for determining the action.
Notice that, for simplicity of notation, here we do not distinguish between $\rho$ and $\tilde\rho$ coordinates.  Rather, we will explicitly rescale the relevant metric components in the thermal gas metric discussed below.

\subsection{Kinetic Term}\label{sec:kinetic term}

In this section, we discuss how we can estimate the kinetic term for the order parameter $\lambda_h$, inspired by the calculation performed in Ref.~\cite{Bigazzi:2020phm} for the Randall-Sundrum and for the Witten-Sakai-Sugimoto models.

We allow $r_h$ to vary with position $\vec x$, and the dependence of $b, f, \lambda$ on $r_h(\vec x)$ must be taken into account. We assume that, for a given value of $r_h$, the metric functions take the same value as in the case where $r_h$ is constant. In other words, we neglect in the equations of motion all the derivatives with respect to $\vec x$. We instead include these derivatives in the action, in particular in the calculation of the Ricci scalar, the kinetic term of $\phi$ and the extrinsic curvature.

Compared to Ref.~\cite{Bigazzi:2020phm}, in Improved Holographic QCD, the task is complicated by the fact that the functions $b,b_0,f$ are not known analytically, and by the logarithmic corrections to AdS in the UV, which require extra care when taking the expansion. In addition, and differently from the constant $r_h$ case, the prescriptions in Eqs.~(\ref{eq:V3 cutoff}), (\ref{eq:beta cutoff}) are not sufficient to determine unambiguously a valid ansatz for the thermal gas metric, such that the divergences in the action $\mathcal{S}_\mathrm{BH}-\mathcal{S}_\mathrm{TG}$ cancel at order $(\nabla r_h)^2$.

Given the above difficulties, we limit ourselves to an educated guess of the kinetic term, which we will validate below.
Firstly, the action is proportional to $M_p^3 N_c^2$. A factor of $\beta$ comes from integrating along the time component $\int\de t$. Next, we notice that the terms depending on $r_h'(\rho)$ in Eq.~(\ref{eq:BH metric varying rh}) are, in the UV limit $r\to 0$, proportional to $(1-2r_h\mathcal{Q}'/\mathcal{Q})^2$. The kinetic term, after subtracting the actions of the BH and of the TG solutions, must come from the behaviour in the UV of the scale factor, the cut-off $\epsilon$, and the blackening factor $f$. These are parametrized in terms of $45/8\, \mathcal{G}$ and $C/4$. Finally, we want to trade the derivative $r_h'(\rho)$ for $\vec\nabla\lambda_h$, and we divide the integrand by $r_h$ for dimensional consistency.
Hence, our ansatz for the kinetic term is
\begin{equation}\label{eq:kin ansatz appendix}
    \mathcal{S}_\mathrm{eff}^\mathrm{kin} = M_{Pl}^3 N_c^2 \, \beta \int \de^3 x \, (\vec\nabla \lambda_h)^2 \, \left(\frac{\partial \log r_h}{\partial \lambda_h}\right)^2
    \left( \frac{45}{8} \mathcal{G}(r_h) + \frac{C(r_h)}{4} \right)
    \left(1 - 2 r_h\frac{\mathcal{Q}'(r_h)}{\mathcal{Q}(r_h)} \right)^2 \,,
\end{equation}
where we left implicit the dependence of $r_h$ on $\vec x$.
Although our ansatz may seem rather arbitrary at this point, it passed two non-trivial checks.
We first use Eq.~(\ref{eq:R trace einstein}) to write the action without referring to the potential $V(\phi)$. We then compute the action on the BH and the TG solution, with the metric of Eq.~\eqref{eq:BH metric varying rh},
including the dependence of $b,f,\tilde\epsilon$ on $r_h(\vec x)$:
\begin{equation}
    b = b(r,r_h(\rho))\,, \quad f = f(r,r_h(\rho)) \,, \quad \tilde\epsilon = \tilde\epsilon(r_h(\rho)) \,,
\end{equation}
where $r_h(\rho)$ can be seen as a boundary condition in solving for $b,f,\lambda$. Again, at any given position $\vec x$ and for a fixed value of $r_h(\vec x)$, we assume for $b,f,\lambda$ the same value that they take in the constant $r_h$ case. In particular, the UV dependence is that of Eqs.~(\ref{eq:b0 UV})-(\ref{eq:f UV}) and \eqref{eq:deltaepsilon}.
Being interested in spherical bubble configurations, we use spherical coordinates with $\rho = (\vec x^2)^{1/2}$ but this is not essential for our result.
We then computed the finite part of the action, at first order in $(r_h')^2$, assuming that the integral could be performed on the UV boundary as for the constant $r_h$ case. The result agreed with Eq.~\eqref{eq:kin ansatz appendix}, up to possible $\mathcal{O}(1)$ factors in the coefficients of $\mathcal{G},C$, depending on the regularization used in the UV.
As a second cross-check, we consider the surface tension computed in Sec.~\ref{sec:surface tension}. This depends on $k(\lambda_h)$, and we consider the $\mathcal{O}(1)$ agreement of our result with the lattice calculation a non-trivial check of the validity of our result, at least in its order of magnitude.

Equation~\eqref{eq:kin ansatz appendix} is written using the fifth-dimension coordinate $r$, while we work with the scalar variables $X(\lambda),Y(\lambda)$. We found that the best numerical strategy to obtain $r_h\equiv r(\lambda_h)$ is to use Eq.~\eqref{eq:r lambda horizon} and rewrite
\begin{equation}
    r_h = \frac{12\pi T_h}{V_h b_h^2} \rho_h = \frac{3\mathcal{Q}^2}{V_h}\rho_h
\end{equation}
with
\begin{equation}
    \rho_h \equiv - \left.\frac{d\log b}{d \log r}\right|_{r=r_h} = \int_0^{\lambda_h} \frac{d\lambda}{3\lambda|X|} \exp \left[-\int_\lambda^{\lambda_h}\frac{1-4X^2}{3|X|}\frac{d\tilde\lambda}{\tilde\lambda}\right]
\end{equation}
and hence
\begin{equation}
    \left(1- 2 \frac{\partial \log\mathcal{Q}}{\partial \log r_h} \right)^2\left(\frac{\partial \log r_h}{\partial \lambda_h}\right)^2 =
    \left[ \frac{d}{d\lambda_h} \log\frac{\rho_h}{V_h}\right]^2
\end{equation}

Finally, as discussed above, the thermodynamic variables can be obtained from $\mathcal{G}, C$. It is thus convenient to rewrite
\begin{equation}
    \frac{M_{Pl}^3 N_c^2}{T}\left( \frac{45}{8} \mathcal{G} + \frac{C}{4} \right) =
    \frac{11}{32}s + \frac{3}{8}\frac{F}{T}
\end{equation}
thus
\begin{equation}
    \mathcal{S}_\mathrm{eff}^\mathrm{kin} = T_c^2 N_c^2 \int \de^4 x \, k \, (\vec\nabla \lambda_h)^2
\end{equation}
with
\begin{equation}\label{eq:kin appendix}
    k = \left(\frac{T}{T_c}\right)^2 \left(\frac{11}{32}\frac{s}{N_c^2T^3} + \frac{3}{8}\frac{F}{N_c^2T^4} \right)
        \left(1 - 2 \frac{d \log\mathcal{Q}}{d\lambda_h} \bigg/ \frac{d\log r_h}{d\lambda_h} \right)^2
        \left(\frac{\partial \log r_h}{\partial \lambda_h}\right)^2\,.
\end{equation}

Figure~\ref{fig:kinetic term} shows the coefficient $k$ of the kinetic term. The right panel zooms in on the most relevant region for tunnelling, with the dashed (dot-dashed) grid lines referring to the values at $\lambda_{h,c}$, ($\lambda_{h,\mathrm{min}}$). The kinetic term in this region is of the order $\mathcal{O}(10^{-1}-1)$. For comparison, in Ref.~\cite{Morgante:2022zvc} a smaller value $1/(16\pi^2)\approx0.006$ was assumed.

Although not necessary to solve the bounce equation, it is interesting to derive the canonically normalized field $\tilde\lambda_h$
\begin{equation}
    \de\tilde\lambda_h = T_c N_c\sqrt{2k}\,\de\lambda_h\,,\qquad
    \tilde\lambda_h = T_c N_c\int^{\lambda_h} \de \lambda'_h \, \sqrt{2 k(\lambda'_h)} 
\end{equation}
where the lower integration limit is arbitrary. In terms of $\tilde\lambda_h$ the action takes the form
\begin{equation}\label{eq:eff action lambdah canonical}
    \mathcal{S} = \frac{1}{T} \int \de^3 x \, \left( \frac{1}{2} (\vec\nabla \tilde\lambda_h(\vec x))^2 + V_\mathrm{eff} (\tilde\lambda_h(\vec x), T) \right)
\end{equation}
where, with a slight abuse of notation, we wrote $V_\mathrm{eff} (\lambda_h(\tilde\lambda_h(\vec x)), T)$ as simply $V_\mathrm{eff} (\tilde\lambda_h(\vec x), T)$.
It is interesting to notice that, since in the IR ($\lambda_h\gg1$) $k(\lambda_h)\sim \lambda_h^{-4}$, the integral asymptotes to a finite value for $\lambda_h\to\infty$. In other words, the infinite field range of $\lambda_h$ is traded for a finite field range for $\tilde\lambda_h$. This will matter when we analyse the tunnelling rate.

Figure~\ref{fig:Veff} shows the effective potential, plotted as a function of $\lambda_h$ and of $\tilde\lambda_h$.

\subsection{Tunnelling Action}\label{sec:bounce}

Assuming an $\mathrm{O}(3)$-symmetric bubble with $\rho=(\vec x^2)^{1/2}$, the equation of motion for $\lambda_h(\rho)$ with a non-canonical kinetic term is
\begin{equation}\label{eq:bounce eom appendix}
    \frac{d^{2}\lambda_{h}}{d\rho^{2}} + \frac{2}{\rho}\frac{d\lambda_{h}}{d\rho} + \frac{1}{2 k}\frac{d k}{d\lambda_{h}}\left(\frac{d\lambda_{h}}{d\rho}\right)^{2} = \frac{1}{2N_c^2 T_c^2 \,k}\frac{\partial V_\mathrm{eff}}{\partial\lambda_{h}} \,,
\end{equation}
with boundary conditions
\begin{equation}\label{eq:bounce bc appendix}
    \left\{
        \begin{array}{l}
            \lambda_h(\rho\to\infty) = \lambda_h^\mathrm{BBH}\,, \\
            \displaystyle \frac{d\lambda_h}{d\rho} (0) = 0\,. 
        \end{array}
    \right.
\end{equation}
It is convenient to get rid of the $N_c,T_c$ dependence in the equation of motion by defining
\begin{equation}
    y \equiv T_c\,\rho \,,\qquad \tau\equiv \frac{T}{T_c} \,,\qquad \widetilde V_\mathrm{eff} \equiv \frac{V_\mathrm{eff}(\lambda_{h},T)}{N_c^2 T_c^4} \,,
\end{equation}
If $k$ is $\lambda_h$-dependent, as in Eqs.~\eqref{eq:kin}\,,\eqref{eq:kin appendix}, it is convenient to make the equation of motion~\eqref{eq:bounce eom appendix} first order by defining
\begin{equation}
    p(y) \equiv \frac{1}{N_c T_c}\,\tilde\lambda_h'(y) = \sqrt{2 k} \, \lambda_h'(y) \,.
\end{equation}
In terms of $p(y),\lambda_h(y)$ we get
\begin{equation}\label{eq:bounce eom 1st order}
    \begin{cases}
        \displaystyle \frac{dp}{dy} + \frac{2}{y}p = \frac{1}{2 k(\lambda_h)} \frac{\partial \widetilde V_\mathrm{eff}}{\partial\lambda_{h}}\,, \\
        \displaystyle \lambda_h'(y) = \frac{p(y)}{\sqrt{2k(\lambda_h)}}\,, \\
        \displaystyle p(0)=0\,,\\
        \lambda_h(\rho\to\infty) = \lambda_h^\mathrm{BBH}\,.
    \end{cases}
\end{equation}
The last equation has to be matched by a shooting procedure, imposing a boundary condition for $\lambda_h(0)$ and adjusting it until $\lambda_h(\rho\to\infty)= \lambda_h^\mathrm{BBH}$ is reached within some precision.
The action can be integrated directly from the equation of motion solver using that, on shell,
\begin{equation}
    \mathcal{S} = \frac{1}{3T} \int \de^3 x \, (\vec\nabla \tilde\lambda_h(\vec x))^2 = \frac{4\pi}{3} \frac{N_c^2}{\tau}\int \de y \, y^2 p^2(y)
\end{equation}

\bibliography{reference}
\end{document}

%% file: preamble.tex
\usepackage[utf8]{inputenc}
\usepackage{amsmath}
\usepackage{bm}
\usepackage{amsfonts}
\usepackage{graphicx}
\usepackage{epstopdf}
\usepackage{hyperref}
\usepackage{array}
\usepackage{soul}
\usepackage[dvipsnames]{xcolor}
\usepackage{comment}
\usepackage[T1]{fontenc}
\enlargethispage{\baselineskip}
\usepackage[normalem]{ulem} %allows to strike out text. Without normalem it conflicts with \emph

\hypersetup{
    colorlinks=true,
    citecolor=ForestGreen,
    linkcolor=Blue,
    urlcolor=magenta%,
    }

\newcommand*{\lh}[1]{\lambda_{h}}
 
\newcommand*{\lc}[1]{\lambda_{c}}
\newcommand*{\lo}[1]{\lambda_{0}}

\newcommand{\de}{\mathrm{d}}

\newcommand{\SU}[1]{\mathrm{SU}(#1)}